\documentclass[12pt,a4paper]{ociamthesis}  

\usepackage{amssymb, amsmath, bm, titlesec, braket, physics, mathtools, graphicx, xcolor, float, inputenc, lipsum, authblk, makecell, array, todonotes, hyperref, mdwlist, booktabs, colortbl, setspace,geometry}

\usepackage{biblatex}
\title{\textbf{Twistor approaches to gravity correlation functions in (A)dS$_4$}}   
\author{Meenakshi Venkatadri}             
\date{Trinity 2025}                       

\begin{document}
\doublespacing
\pagenumbering{roman} 

\begin{titlepage}
    \centering

    \vspace*{2cm}

    {\Huge\bfseries
    Novel twistor integral formulae for spectra of
    massive scalar fields in $(A)dS_4$
    \par}

    \vspace{1.5cm}

    {\Large Meenakshi Venkatadri \par}

    \vspace{2cm}

    {\large A dissertation submitted for the degree of \par}

    \vspace{0.4cm}

    {\Large MSc in Mathematical and Theoretical Physics \par}

    \vspace{0.5cm}

    {\large University of Oxford \par}

    \vspace{0.8cm}

    {\large Trinity 2025 \par}

    \vfill

\end{titlepage}

\section*{\centering Acknowledgements}

{\small

I would like to express my gratitude to everyone who has contributed to the completion of this dissertation.

I am grateful to the Oxford and Cambridge Society of India (OCSI) and the ETS TOEFL organisation for helping fund my studies and research at Oxford. I would like to thank Dr. Lionel Mason for his guidance throughout this research and for sharing his expertise in twistor theory. I am particularly thankful to Dr. Stephen Huggett for helping me learn the fundamentals of twistor theory. I would also like to acknowledge Adam Kmec, whose assistance with various calculations was extremely valuable.

Finally, I would like to thank my family and friends for their constant encouragement. I am also grateful to my professors at IISER Tirupati, the University of Oxford, and IISc Bengaluru for their invaluable guidance and support.
}  
\begin{abstract}

This dissertation provides a novel geometric framework to construct twistor integral formulae for massive solutions in curved and conformally flat spacetimes, specifically focusing on $AdS_4$. We do so for the Poincaré patch in  $AdS_4$ by defining modified coordinates for which we propose an infinity twistor and a contact form. By analysing the action of conformal generators in twistor space, we derive a family of massive solutions with a discrete mass spectrum $M(n) =  n^2 \pm n\sqrt{17} +2$, indexed by integers $n$. These solutions are expressed through the twistor integral formulae, both in the bulk and at the boundary of $AdS_4$. Our results indicate a possible novel geometric connection with known Bessel function solutions in Poincaré coordinates, suggesting that twistor methods align naturally with classical analytic approaches.

The formalism we propose is inherently conformal and readily generalisable to other conformally flat backgrounds such as de Sitter space, with modifications determined by the curvature-dependent structure of the infinity twistor. We finally briefly discuss future directions, including computing correlation functions from twistor data and extending the framework to higher-spin fields, with potential implications for gravitational theories and quantum field theory in curved spacetimes.
\end{abstract}


\tableofcontents        

\newpage
\pagenumbering{arabic} 


\chapter{Introduction}

Twistor theory, formulated by Roger Penrose, is a geometric approach to unifying gravity and quantum mechanics. In its early conception, twistors were motivated by spin networks as a combinatorial attempt to discretise spacetime\cite{penrose1971angular}. Although modern twistor theory still maintains connections to spin networks, its formalism has shifted significantly. Penrose's twistor theory essentially posits an underlying complex structure from which spacetime and quantum mechanics arise. The twistor correspondence relates spacetime points to two-dimensional subspaces of a four-dimensional complex space, the twistor space. Building on this, the Penrose transform describes massless fields through cohomology classes in a projective twistor space. From this, we find that one of the main advantages of twistor theory is in translating solutions to differential equations to geometric objects in complex spaces.

With its firm foundations in geometry, twistor theory has grown in its applications in areas of physics such as quantum field theory, scattering amplitudes, integrability, and differential equations. In recent decades, twistor theory has found advancements such as the following.

1. Quantum Field Theory: twistor techniques are capable of studying scattering amplitudes at the tree level\cite{adamo2013twistor}.

2. Integrability: twistor methods are used to address nonlinear systems, such as self-dual Yang-Mills \cite {ward1990integrable}.

3. String Theory: The program on twistor-string theory provides insight in Yang-Mills scattering amplitudes\cite{witten2004perturbative}.

Twistor theory is rigorously formulated and has been thoroughly investigated in flat spacetimes. Consequently, it makes valuable contributions to studying conformal and asymptotically flat spacetimes. However, despite these advances, twistor theory remains an open research area in curved spacetimes. This project aims to extend and improve twistor techniques to curved spacetimes, specifically ds and AdS backgrounds, which have constant cosmological constants and are of substantial interest in cosmology. 

This opening chapter offers a concise overview of the twistor language and methods that will inform future calculations. We will first recap the spinor notation, which is the central convention followed in almost all modern research articles on twistor theory. We shall also present the mathematical background in cohomology sheaves necessary to understand the Penrose integral formulae in flat spacetime.
\section{Spinor algebra and z.r.m. equations}

In this section, we follow the treatment given in Adamo's 2017 lecture notes \cite{adamo2017lectures}.

Spinor representations play a central role in modelling spacetime symmetries, which are crucial in the geometry of twistor theory. Therefore, the mathematical notation used in twistor theory is widely inspired by the spinor representation of the Lorentz group. A vector in complexified Minkowski space $\mathbb{M}_{\mathbb{C}}$ can be expressed in the $\left( \frac{1}{2},\frac{1}{2}\right)$ of $SL(2,\mathbb{C})\times SL(2,\mathbb{C})$ using Pauli matrices as follows\cite{adamo2017lectures}:

\begin{equation}
x^{\alpha \dot{\alpha}} := \frac{\sigma_{a}^{\alpha \dot{\alpha}}}{\sqrt{2}} x^{a}
\end{equation}
where the undotted and dotted indices correspond to the $\left( \frac{1}{2},0\right)$ and $\left( 0,\frac{1}{2}\right)$ representations, respectively. The dotted and undotted indices refer to positive and negative chiralities. Subsequently, the norm of a complexified Minkowski vector $x^a$ is twice the magnitude of the determinant of the matrix $x^{\alpha \dot{\alpha}}$ . Hence, null vectors on $\mathbb{M}_{\mathbb{C}}$ decompose into two Weyl spinors by 

\begin{equation}
x^{\alpha \dot{\alpha}} = a^\alpha \tilde{a}^{\dot{\alpha}}.
\end{equation}
The above expression reflects that null vectors, essential to describing massless particles, can be decomposed into pairs of Weyl spinors, each corresponding to one of the chiralities. Spinor indices are raised and lowered by the two-dimensional Levi-Civita symbols.

\begin{equation}
\epsilon_{\alpha \beta} =
\begin{pmatrix}
0 & 1 \\
-1 & 0
\end{pmatrix}
= \epsilon_{\dot{\alpha} \dot{\beta}}
\end{equation}
The Levi-Civita symbols play an analogous role to the metric tensor on spacetime, where the latter manipulates indices of vectors. From such manipulations, we obtain the transformations $a_{\alpha} := a^{\beta} \epsilon_{\beta \alpha}$ and $b^{\alpha} := \epsilon^{\alpha \beta} b_{\beta}$. Using the matrix form of $\epsilon_{\alpha \beta}$, one can verify that the symbols satisfy $\epsilon^{\alpha \beta} \epsilon_{\alpha \beta} = 2$ and $\epsilon^{\alpha \beta} \epsilon_{\gamma \beta} = \delta^{\alpha}_{\gamma}$. The raising and lowering of indices are especially useful while constructing invariant quantities. Furthermore, it is convenient to define the inner products of spinors in dotted and undotted indices by

\begin{equation}
\langle a\ b \rangle = a^{\alpha} b_{\alpha} = a^{\alpha} b^{\beta} \epsilon_{\beta \alpha},
\end{equation}

\begin{equation}
[a\ b] = a^{\dot{\alpha}} b_{\dot{\alpha}} = a^{\dot{\alpha}} b^{\dot{\beta}} \epsilon_{\dot{\beta} \dot{\alpha}} \quad.
\end{equation}
allowing one to build scalar quantities from objects with spinor components. Twistor space $\mathbb{T}$ is a complex vector space, and its coordinates are accordingly complex 4-component vectors $(Z^1,Z^2,Z^3,Z^4)$. The projective twistor space $\mathbb{P} \mathbb{T} \subset \mathbb{CP}^{3} \subset \mathbb{C}^{4}$ is therefore a subset of $\mathbb{CP}^{3}$ and its coordinates $(Z^1,Z^2,Z^3,Z^4)$ are identified up to scaling by non-zero complex numbers. However, a twistor can also be expressed as a combination of one dotted and one undotted Weyl spinor \cite{adamo2017lectures}:

\begin{equation}
Z^{A} = \left( \mu^{\dot{\alpha}}, \lambda_{\alpha} \right) \in \mathbb{PT}
\end{equation}
To specify the subset of $\mathbb{CP}^{3}$ that describes twistor space, we use the incidence relations, which relate twistor space coordinates to spacetime vectors, effectively embedding the geometry of spacetime into twistor space:

\begin{equation}
\mu^{\dot{\alpha}} = x^{\alpha \dot{\alpha}} \lambda_{\alpha}\quad.
\end{equation}
Specifying a vector $x^{\alpha \dot{\alpha}}$ in the incidence relations restricts twistors to a Riemann sphere $\mathbb{CP}^1$ in $\mathbb{PT}$ that is generally referred to as a line X in twistor space.

With this picture in mind, the zero rest mass(z.r.m.) equations of a field of helicity $h$ are given by \cite{adamo2017lectures}

\begin{equation}
h > 0 : \quad \partial^{\beta\dot{\alpha}_{1}} \phi_{\dot{\alpha}_{1} \ldots \dot{\alpha}_{2|h|}} = 0,
\end{equation}

\begin{equation}
h = 0 : \quad \partial^{\alpha \dot{\alpha}} \partial_{\alpha \dot{\alpha}} \phi = 0,
\end{equation}

\begin{equation}
h < 0 : \quad \partial^{\alpha_1 \dot{\beta}} \phi_{\alpha_{1} \ldots \alpha_{2|h|}} = 0.
\end{equation}
where $\phi_{\dot{\alpha}_{1} \ldots \dot{\alpha}_{2|h|}}$ is a positive helicity field, $\phi$ a scalar and $\phi_{\alpha_{1} \ldots \alpha_{2|h|}}$ a negative helicity field. These equations are particularly interesting as they are conformally invariant. The property of conformal invariance is significant as it implies that the field equations may not be restricted to the flat metric, allowing them to be extrapolated into describing physics in conformally flat spacetimes as well. Thus, the zero rest mass (z.r.m.) equations can often be extended to conformally flat spacetimes, as seen in the next chapter.

\section{Sheaf cohomologies}

The primary reference for this section is Huggett and Tod's 'An Introduction to Twistor Theory' \cite{huggett1994introduction}.

The concept of cohomology sheaves has been significant in creating integral solutions to field equations. Hence, we shall examine the necessary notions to construct the Penrose transform. Sheaves are constructed from preliminary objects called presheaves. A presheaf $S$ on a topological space $X$ is an assignment $U \longrightarrow S(U)$
where $U$ is an open set in $X$ \& $S(U)$ is an Abelian group. The elements of $S(U)$ are called sections of $U$. The sections satisfy the conditions below \cite{hazewinkel2000handbook}\cite{Maddock2009}:

1. $\quad \forall \quad$ two open sets $V \subset U, \quad \exists$ a restriction homomorphism 
$\gamma_{U}^{V}: S(U) \rightarrow S(V)$ between sections of the sets.

2. $\quad \forall \quad$ three open sets $W \subset V \subset U, $ we have $\quad
\gamma_{U}^{V} \circ \gamma_{V}^{W}=\gamma_{U}^{W}$.

Given a section $s \in S(U)$, we can denote
$\left.s\right|_{V} \equiv \gamma_{U}^{V}(s)$. So now, from presheaves, we can extend these ideas to sheaves. A presheaf $S$ is said to be a sheaf if it satisfies two extra conditions: (Supposing $\left\{U_{i}\right\}$ is an open cover of open set $U$)\cite{hazewinkel2000handbook}\cite{pramath2021lecture1}

1. If $s, s^{\prime} \in S(U)$ agree on $U_{\alpha}$, that is $\left.s\right|_{U_{\alpha}}=\left.s'\right|_{U_{\alpha}} \Leftrightarrow \gamma_{U_{\alpha}}^{U}(s)=\gamma_{U_{\alpha}}^{U}\left(s^{\prime}\right)$ then $s=s'$. \\
2. For any collection of sections $s_{\alpha} \in S\left(U_{\alpha}\right)$ that pairwise agree on the overlap of their domains, i.e. $\left.\quad s_{i}\right|_{U_{i} \cap U_{j}}=\left.s_{j}\right|_{U_{i} \cap U_{j}}$,  $\exists \quad s \in S(U)$ such that 
$\left.s\right|_{U_{i}}=s_{i} \quad \forall \quad i \in I$.

Huggett and Tod, however, introduce an equivalent definition of sheaves that often serves our purposes better in the context of twistor theory. This refers to an alternative but equivalent definition of sheaves that is more suited to the computational needs of the Penrose transform. So, equivalently, one may say that given a topological space $X$, the sheaf over $X$ is another topological space $S$ with the mapping $\pi: S \rightarrow X$ such that \cite{huggett1994introduction}
\begin{enumerate}
  \item $\pi$ is a local homeomorphism.
  \item The stalks $\pi^{-1}(x)$ are Abelian groups.
  \item Group operations are continuous.
\end{enumerate}
Moreover, sections of $S$ are continuous maps
$s: X \rightarrow S$ such that $\pi\circ s = \mathrm{id}_X
$. 

One can also construct maps between two sheaves. Specifically, maps that are sheaf homomorphisms preserve both the algebraic and topological properties of the stalks. Hence, let us define such mappings. If $S$ and $\tau$ are sheaves over the same topological space $X$, a continuous map $\varphi: S \rightarrow \tau$ is said to be a sheaf homomorphism if \cite{huggett1994introduction}

\begin{enumerate}
  \item It preserves stalks $\varphi: S_{x} \rightarrow \tau_{x} \quad \forall \quad x \in X$.
  \item It is a group homomorphism on each stalk.
\end{enumerate}
Note that the zero sheaf is indicated by $0$ and is such that $0(U)=0 \quad \forall$ open subset $U \subset X$. The zero sheaf plays an important role in homological algebra, often as a trivial sheaf in constructions such as exact sequences. 

Given the above definition of sheaves, it is convenient to define cohomologies using cochains. 
Let $S$ be a sheaf over a topological space $X$ and $\left\{U_{i}\right\}$ be an open cover of $X$. Here we use the notation $\left[U_{i} \cap U_{j} \equiv U_{i j}\right]$. A $p$-cochain $\left\{f_{i_{0} . . . i_{p}}\right\}$  is the  collection of sections 
$f_{i_{0} \ldots i_{p}} \in S\left(U_{i_{0} \ldots i_{p}}\right)$, with one section from each 
$p+1$-fold intersection of sets $U_{i}$ satisfying  $\quad f_{i_{0} \ldots i_{p}}=f_{\left[i_{0} \ldots i_{p}\right]}$ (complete skew symmetricity).
The set of all $p$-cochains $\equiv C^{P}\left(\left\{U_{i}\right\}, S\right)$ forms an Abelian group, inheriting structures from the sheaf. Now, we can define maps between these sets. To begin with we can define a map $\delta_{0}$ by \cite{huggett1994introduction}

\begin{equation}
\delta_{0}: C^{0}\left(\left\{U_{i}\right\}, S\right) \longrightarrow C^{1}\left(\left\{U_{i}\right\}, S\right)
\end{equation}

\begin{equation}
\left\{f_{i}\right\} \longmapsto 
\rho_{j} f_{i}  
- \rho_{i} f_{j} 
\equiv 2\rho_{[i} f_{j]}
\end{equation}
where $\left\{f_{i}\right\}$ is a collection of sections and $\rho_{i} f_{j}$ is the restriction of section $f_j$ to the intersection $U_{i} \cap U_{j}$. It is useful to observe that the kernel of this map $\operatorname{Ker} \delta_{0}=\left\{\left\{f_{i}\right\} \in C^{0}\left( U_{i}\right\}, S\right)\left| \quad f_{i}\right|_{U_{i} \cap U_{j}}=\left.f_{j}\right|_{U_i \cap U_{j}} \forall \quad i, j\} = S(X)$ is equal to the section associated with the whole topological space X. $\delta_{0}$ can be extended to the general "p-th Coboundary map" $\delta_{p}$ by \cite{huggett1994introduction}

\begin{equation}
\begin{aligned}
\delta_{p} :\quad & C^{p} \longrightarrow C^{p+1} \\
& \left\{f_{i_{0} \ldots i_{p}}\right\} \longmapsto 
\left\{(p+1) \, p_{\left[ i_{p+1} \right.} f_{i_{0} \ldots i_{p}} \left. \right] \right\}.
\end{aligned}
\end{equation}
From the skew-symmetry of the map, it is simple to see that $\delta_{p+1} \circ \delta_{p}=0$. The coboundary map is the most crucial definition for constructing Čech cohomology. Its kernel is used to define the cocycles $Z^p$ \cite{huggett1994introduction}:

\begin{equation}
Z^{p}\left(\left\{U_{i}\right\}; S\right) = \operatorname{ker} \delta_{p} \quad \text{(p-cocycles)}.
\end{equation}
And the image set is used to define the coboundaries \cite{huggett1994introduction}.

\begin{equation}
B^{p}\left(\left\{U_{i}\right\}; S\right) = \operatorname{Im} \delta_{p-1} \quad \text{(p-coboundaries)}
\end{equation}
By quotienting out the coboundaries, we ultimately obtain the definition of Čech cohomology \cite{huggett1994introduction}.

\begin{equation}
\breve{H}^{p}\left(\left\{U_{i}\right\}; S\right) = \frac{Z^{p}\left(\left\{U_{i}\right\}; S\right)}{B^{p}\left(\left\{U_{i}\right\}; S\right)} \quad \text{(Čech cohomology)}
\end{equation}

Properties of the Čech cohomologies over topological spaces are extracted through constructions of exact sequences. An exact sequence of cohomologies follows from those of the sheaves themselves. We shall quickly discuss how that is the case. A short exact sequence of sheaves over a topological space $X$ is a sequence of sheaves and sheaf homomorphisms

\begin{equation}
0 \longrightarrow A \xrightarrow{\varphi} B \xrightarrow{\psi} C \longrightarrow 0
\end{equation}
which is exact at each stage, that is 

\begin{equation}
\begin{aligned}
\operatorname{Ker} \varphi &= 0 \\
\operatorname{Im} \varphi &= \operatorname{Ker} \psi \\
\operatorname{Im} \psi &= C.
\end{aligned}
\end{equation}

The main crux lies in the following theorem: Given a short exact sequence
$0 \xrightarrow{K_{1}} A \xrightarrow{\alpha} B \xrightarrow{\beta} C \xrightarrow{K_{2}} 0$ on a topological space $X, \exists$ a long exact sequence \cite{huggett1994introduction}

\begin{equation}
\begin{aligned}
& 0 \rightarrow \breve{H}^{0}(X ; A) \xrightarrow{\alpha^{*}} \breve{H}^{0}(X ; B) \xrightarrow{\beta^{*}} \breve{H}^{0}(X ; C) \\
& \xrightarrow{\delta^{*}} \breve{H}^{1}(X ; A) \xrightarrow{\alpha^{*}} \breve{H}^{1}(X ; B) \xrightarrow{\beta^{*}} \breve{H}^{1}(X ; C).
\end{aligned}
\end{equation}
By taking A, B, and C to be appropriate sheaves of homomorphic, twistor, and spinor-valued functions, respectively, one arrives at the major isomorphism formula - the Penrose transform \cite{huggett1994introduction}:\\
$\breve{H}^{1}\left(\mathbb{P} \mathbb{T}^{+} ; \mathcal{O}(- h-2)\right) \simeq\{$ z.r.m. fields of helicity h holomorphic on $\left.\mathbb{M_C}^{+}\right\}$\\
$\breve{H}^{1}\left(\mathbb{PT} ^{+} ; \mathcal{O}( h-2)\right) \simeq$ z.r.m. fields of helicity -h holomorphic on $\left.\mathbb{M_C}^+\right\}$.

The Penrose transform is a profound mathematical construction which connects different spaces of functions, encoding the transformation between massless fields and cohomology classes. Since twistor space is an inherent complex manifold, modern works in the field have tended to adopt Dolbeault cohomologies instead of their Čech counterparts due to their built-in holomorphic structure. This is not problematic since Čech cohomologies on complex manifolds are isomorphic to Dolbeault cohomologies. Although Čech cohomologies provide a great intuitive understanding of topological aspects of germs, Dolbeault cohomologies can be particularly advantageous in dealing with complex structures. For this reason, we shall adopt the Dolbeault framework for calculations in our research.

In the following section, we shall recap some basic mathematical foundations leading up to Dolbeault cohomologies and their representation of the Penrose transform.

\section{Dolbeault cohomology and the twistor integral formulae}

In this section, we follow the treatment of Maddock (2009) \cite{Maddock2009} and Adamo\cite{adamo2017lectures}.

Dolbeault cohomologies are built on complex manifolds. This propels our discussion to a geometric setting where holomorphic and anti-holomorphic structures coexist. To recap , a complex manifold\cite{Maddock2009} is a differentiable manifold $X$ that admits

\begin{enumerate}
  \item An open cover $\left\{U_{\alpha}\right\}.$
  \item Charts $\left\{\left(U_{\alpha}, \phi_{\alpha}\right)\right\}$ where $\phi_{\alpha}: U_{\alpha} \longrightarrow \mathbb{C}^{n} \simeq \mathbb{R}^{2 n}$ are smooth maps.
  \item $\phi_{\alpha} \cap \phi_{\beta}^{-1}$ are holomorphic on
$\phi_{\beta}\left(U_{\alpha} \cap U_{\beta}\right) \subseteq \mathbb{C}^{n} \quad \forall \quad \alpha, \beta .$
\end{enumerate}

The holomorphic condition distinguishes complex manifolds from real manifolds and makes Dolbeault theory possible. It is useful to note that one can construct complex manifolds from real manifolds as long as they are even-dimensional. Given such a $2 n$-dimensional real manifold $X$, the complexified tangent space at $p \in X$ is defined to be the complexification of the real tangent space at $p$: 

\begin{equation}
    T_{\mathbb{C}, p}(X):=T_{\mathbb{R}, p}(X) \otimes \mathbb{C}.
\end{equation}

The complexified cotangent space is similarly defined by $T_{\mathbb{C}, p}^{*}(X)=T_{\mathbb{R}, p}^{*}(X) \otimes \mathbb{C}$. This dual space supports the differential forms necessary to define Dolbeault operators.

Let us denote the basis of $T_{\mathbb{R}, p}(X)$ by 2n vectors $\left\{\left.\frac{\partial}{\partial x^{1}}\right|_{p},\left.\cdots \frac{\partial}{\partial x^{n}}\right|_{p}\right.$,
$\left.\left.\frac{\partial}{\partial y_{1}}\right|_{p},\left.\ldots \frac{\partial}{\partial y^{n}}\right|_{p}\right\}
$. Following suit, the the basis of $T_{\mathbb{R}, p}^{*}(X)$ is  $\left\{\left.d x^{1}\right|_{p},\left.\ldots d x^{n}\right|_{p}\right., \left.\left.d y^{1 }\right|_{p},\left.\ldots d y^{n}\right|_{p}\right\}.
$ Since the set of complex numbers $\mathbb{C}$ is a 1-dimensional complex vector space, we can set $e$ as its basis. This means that the basis of $T_{\mathbb{R}, p}(X) \times \mathbb{C}$ can be expressed as  $\left\{\left.\frac{\partial}{\partial x^{i}}\right|_{p} \otimes e,\left.\frac{\partial}{\partial y^{i}}\right|_{p} \otimes e\right\}$. To simplify notations, we will rewrite 
$$
\begin{aligned}
& \left.\frac{\partial}{\partial x^{i}}\right|_{p} \otimes e \equiv\left.\frac{\partial}{\partial x^{i}}\right|_{p} \\
& \left.\frac{\partial}{\partial x^{i}}\right|_{p} \otimes e\equiv\left.\frac{\partial}{\partial y^{i}}\right|_{p}.
\end{aligned}
$$
Since $T_{\mathbb{R}, P} \otimes \mathbb{C}$ is a vector space over complex numbers, we can define new coordinates $z^{i}=x^{i}+i y^{i} ; \quad x^{i}, y^{i} \in \mathbb{R}$. These lead to new basis vectors:

$$
\begin{aligned}
& \partial / \partial z^{i}=\frac{1}{2}\left(\partial / \partial x^{i}-i \partial / \partial y^{i}\right) \\
& \partial / \partial \bar{z}^{i}=\frac{1}{2}\left(\partial / \partial x^{i}+i \partial / \partial y^{i}\right).
\end{aligned}
$$
Therefore, $\frac{\partial}{\partial z^{i}}, \frac{\partial}{\partial \bar{z}^{i}}$ form a basis of $T_{\mathbb{R}, p} \otimes \mathbb{C}$. Similarly, we see that for the cotangent space 

$$
\begin{aligned}
& d z^{i}=d x^{i}+i d y^{i} \\
& d \bar{z}^{i}=d x^{i}-i d y^{i}
\end{aligned}
$$
forms a basis of $T_{\mathbb{R}, p}^{*} \otimes \mathbb{C}$. Therefore, now we are prepared to define sets $\Lambda_{p}^{1,0}(X)=\operatorname{span}_{\mathbb{C}}\left\langle d z^{i}\right\rangle$ and $\Lambda_{p}^{0,1}(X)=\operatorname{span}_{\mathbb{C}}\left(d \bar{z}^{i}\right\rangle$. Together, these provide the Dolbeault decomposition\cite{Maddock2009}

\begin{equation}
T^{*}_{\mathbb{C},p}(X) = \Lambda_{p}^{1,0}(X) \oplus \Lambda_{p}^{0,1}(X).
\end{equation}
We can extend sets $\Lambda_{p}^{1,0}(X)$ and $\Lambda_{p}^{0,1}(X) $ to higher degree forms by: \begin{equation}
\Lambda_{p}^{k, 0}(X) = \left( \Lambda_{p}^{1,0}(X) \right)^{\wedge k}, \quad
\Lambda_{p}^{0, q}(X) = \left( \Lambda_{p}^{0,1}(X) \right)^{\wedge q}.
\end{equation}
And define a general form 

\begin{equation}
\Lambda_{p}^{k, q}(X) = \Lambda_{p}^{k, 0}(X) \wedge \Lambda_{p}^{0, q}(X).
\end{equation}
This forms a vector bundle over X, with the projection map $\pi$ as

\begin{equation}
\Lambda_{p}^{k, q}(X) \xrightarrow{\pi} X.
\end{equation}
The smooth sections of this bundle are called $(k, q)$- forms on $X$. These forms serve as the domains for the Dolbeault differential operator.

From the sets $\Lambda_{p}^{k, q}(X)$ we can define a map, often called the Dolbeault operator\cite{Maddock2009}: \\
\begin{equation}
\bar{\partial}_{q}: \Lambda^{k, q}(X) \longrightarrow \Lambda^{k, q+1}(X)
\end{equation}
which locally acts as
\begin{equation}
f \cdot dz_{I} \wedge d\bar{z}_{J} \mapsto \sum_{i=1}^{n} \frac{\partial f}{\partial z_{i}} \, d\bar{z}_{i} \wedge dz_{I} \wedge d\bar{z}_{J}
\end{equation}
where $f: X \longrightarrow \mathbb{C}$ is a smooth function on $X$; and using the indexing sets $I=\left\{i_{1}, \ldots i_{k}\right\}$ and 
$J=\left\{j_{1}, \ldots j_{q}\right\}$, we have written forms $d z_{I}=d z_{1} \wedge \ldots d z_{k}$ and  $d \bar{z}_{J}=d \bar{z}_{1} \wedge \ldots d \bar{z}_{q}$. An important property is that  $\bar{\partial}_{q+1} \cdot \bar{\partial}_{q}=0$, which follows from the skew symmetry of the wedge product. This nilpotent property permits us to define Dolbeault cohomology.

Hence, we can now define the Dolbeault cohomology groups from previous holomorphic structures. Fix $k$ and let $X$ be a complex manifold. Denote $\bar{\partial}_{q}: \Lambda^{k, q}(X) \rightarrow \Lambda^{k, q+1}(X)$. The Dolbeault cohomology group is defined to be\cite{Maddock2009}

\begin{equation}
H^{k, q}(X) = \frac{\operatorname{Ker} \bar{\partial}_{q}}{\operatorname{Im} \bar{\partial}_{q-1}}
\end{equation}
and Hodge number \cite{Maddock2009}\begin{equation}
h^{k, q}(X) = \operatorname{dim}_{\mathbb{C}} H^{k, q}(X).
\end{equation}
We can also define the sheaf of holomorphic k-forms on subsets of a complex manifold X. For each open set $U \subseteq X$, define $\Omega^{k}(U)=\operatorname{ker}(\bar{\partial})$ where $\bar{\partial}: \Lambda^{k, 0}(U) \longrightarrow \Lambda^{k, 1}(U)$. We call $\Omega^{k}(U)$ the holomorphic $k$-forms on $U$.
These differential forms are annihilated by $\bar{\partial}$. Hence $\Omega^{k}(U)$ is a subset of of $\Lambda^{k, 0}$.

The Dolbeault theorem provides an isomorphism between the Čech and Dolbeault cohomologies.

Theorem\cite{Maddock2009}: Let $X$ be a complex manifold. $\left\{U_{i}\right\}$ be an open cover of $X$ such that for any intersection $U_{i_{1} \ldots i_{p}}$, $H^{k, q}\left(U_{i_{0}, \ldots i_{p}}\right)=0 \quad \forall \quad q \geqslant 1 .$ Then,

\begin{equation}
\breve{H}^{k}\left(\left\{U_{i}\right\}, \Omega^q\right) \cong H^{k, q}(X).
\end{equation}

This major theoretical result underpins why the Dolbeault and Čech methods are interchangeable. The result links the local holomorphic picture in Čech cohomology and the differential form picture in Dolbeault cohomology. Hence, we may now translate the results from the Penrose transform in the Čech representation to the Dolbeault one. From the equation above, we find that the massless fields in complexified Minkowski space are related to Dolbeault cohomology groups by \cite{adamo2017lectures} 

$H^{0,1}(\mathbb{PT}, \mathcal{O}(2 h-2)) \simeq$ \{ the helicity h z.r.m. fields on $\mathbb{M_C}\}.$ 

Explicitly, their correspondence is expressed in integral formulae \cite{adamo2017lectures}
  : for positive helicity fields $h>0$ by 
\begin{equation}
\phi_{\alpha_{1} \ldots \alpha_{2|h|}}(x) = \int_{X} \langle \lambda\, d\lambda \rangle \wedge \lambda_{\alpha_{1}} \cdots \lambda_{\alpha_{2|h|}} \left. f \right|_{X}
\end{equation}

, for scalar fields $h=0$ by 

\begin{equation}
\phi(x) = \left. \int_{X} \langle \lambda\, d\lambda \rangle \wedge f \right|_{X}
\end{equation}

and for negative helicity fields $h<0$ by 

\begin{equation}
\phi_{\dot{\alpha}_{1} \ldots \dot{\alpha}_{2|h|}}(x) = \left. \int_{X} \langle \lambda\, d\lambda \rangle \wedge \frac{\partial}{\partial \mu^{\dot{\alpha}_1}} \cdots \frac{\partial}{\partial \mu^{\dot{\alpha}_{2|h|}}} f \right|_{X}.
\end{equation}

The formulae above integrate over the Riemann sphere $X \simeq \mathbb{CP}^1$ corresponding to the spacetime point $x$. The function $f$ represents the holomorphic data on twistor space restricted to $X$. Hence, the integral formulae exemplify how massless fields correspond to cohomology classes in projective twistor space $\mathbb{PT}$.

\chapter{The conformally-coupled wave equation}

\section{The massless scalar field equation}

In (complexified) Minkowski space $\mathbb{M_C}$, the massless scalar field equation is expressed by the flat space d'Alembertian acting on the field $\phi_{flat}$ \cite{klein1926quantentheorie}:

\begin{equation} \label{box phi} 
    \square\phi_{flat} = \square_{flat}\phi_{flat} = 0.
\end{equation}
The flat-space d'Alembertian is
\[
  \square_{\rm flat} \;=\;\eta^{\mu\nu}\,\partial_\mu\partial_\nu
  \;=\;-\,\partial_t^2 + \nabla^2\,.
\]. The twistor solution to the \ref{box phi} is of course given by the Penrose integral formula\cite{adamo2013twistor}

\begin{equation}
\phi(x)_{flat}=\left.\int_X\langle\lambda d \lambda\rangle f(Z)\right|_X
\end{equation}
where $x$ is the spacetime coordinate, $Z= (\mu^{\dot{\alpha}}, \lambda_\alpha)$ is the complex four-dimensional twistor coordinate, and X is the Riemann sphere/line (in the twistor space) to which the holomorphic function $f$ is restricted. However, let us now consider the case of conformally flat spaces. We observe that the wave equation in 4-D conformally flat spacetime is only a slightly modified version of equation \ref{box phi} that acquires an extra curvature-dependent term \cite{carranza2019conformal}.

\begin{equation} \label{conformally coupled}
    (\square + R/6)\phi = 0
\end{equation}

The above is referred to as the conformally-coupled wave equation. The conformally-coupled wave equation describes how the curvature of the spacetime influences the dynamics of a scalar field through its coupling with the Ricci scalar $R$. Equation \ref{conformally coupled} will be used as a starting point to construct twistor solutions for massive particles propagating in conformally flat spacetimes. One must first establish the twistor integral solution to equation \ref{conformally coupled} to do so. Intuitively, we expect our ansatz to incorporate the conformal factor for spacetime. Hence, consider the following ansatz:

\begin{equation}
    \phi(x)_{ansatz} =\left.\frac{1}{\Omega} \int_X\langle\lambda d \lambda\rangle f(Z)\right|_X = \frac{1}{\Omega} \phi_{\text {flat }}.
\end{equation}

The above expression can be derived using the conformal scaling expression from Spinors and Spacetime Volume 2\cite{penrose1984spinors}. Consider the conformal rescaling of the metric: 

\begin{equation}
  g_{ab} \longrightarrow \tilde{g}_{ab} = \Omega^2 g_{ab}.
\end{equation}
Penrose and Rindler show that the fields $\phi$ and the cosmological constant $\Lambda$ transform as \cite{penrose1984spinors}

\begin{equation}
  \phi \longrightarrow \tilde{\phi} = \Omega^{-1} \phi,
\end{equation}

\begin{equation}
  \Lambda \longrightarrow \tilde{\Lambda} = \frac{\Lambda + \frac{1}{4} \Omega^{-1} \Box_{\Lambda} \Omega}{\Omega^2}.
\end{equation}
We see that the left-hand side of the conformally coupled wave equation transforms as \cite{penrose1984spinors}

\begin{equation}
  \left( \tilde{\Box}_{\tilde{\Lambda}} + \frac{1}{6} \tilde{R} \right) \tilde{\phi} = \Omega^{-3} \left( \Box_{\Lambda} + \frac{1}{6} R \right) \phi.
\end{equation}
where the cosmological constant $\Lambda$ and Ricci scalar in four-dimensional spacetime are related as 

\begin{equation}
  R = 24 \Lambda.
\end{equation}

Hence, we have the equation

\begin{equation}
  \left( \tilde{\Box}_{\tilde{\Lambda}} + 4 \tilde{\Lambda} \right) \tilde{\phi} = \Omega^{-3} \left( \Box_{\Lambda} + 4 \Lambda \right) \phi.
\end{equation}

When we fix $\Lambda=0$, we refer to the flat case scenario on the right-hand side:

\begin{equation}
  \left( \tilde{\Box}_{\tilde{\Lambda}} + 4 \tilde{\Lambda} \right) \tilde{\phi} = \Omega^{-3} \left( \Box_{\text{flat}} + 0 \right) \phi_{\text{flat}} = 0.
\end{equation}

Since $\square_{flat}\phi_{flat} = 0$, the right-hand side vanishes entirely to give

\begin{equation}
  \left( \tilde{\Box}_{\tilde{\Lambda}} + \frac{\tilde{R}}{6} \right) \frac{\phi_{\text{flat}}}{\Omega} = 0.
\end{equation}

 Rewriting $\tilde{R} = R, \quad \tilde{\Box} = \Box$, we obtain the solution to the conformally coupled wave equation:

\begin{equation}
  \left( \Box + \frac{R}{6} \right) \frac{\phi_{\text{flat}}}{\Omega} = 0.
\end{equation}
We conclude that the ansatz indeed serves our purposes. In conclusion, the solution to equation \ref{conformally coupled} is simply the following. 

\begin{equation}
    \phi(x)=\left.\frac{1}{\Omega}\int_X\langle\lambda d \lambda\rangle f(Z)\right|_X
    \label{CCWE solution}
\end{equation}
We are pursuing this thought for a particularly interesting subset of conformally flat spaces- the de Sitter and anti-de Sitter spaces. To do so, let us first introduce and select a convenient set of coordinates to perform calculations in the following sections.

\section{Setting up 4-D (Anti) de Sitter spaces}

\subsubsection{Anti de-Sitter Spaces}

The anti-de Sitter space is a maximally symmetric solution to Einstein's equations with a constant negative curvature \cite{bengtsson1998anti}. This space is significant in mathematical physics, particularly due to the AdS/CFT correspondence that suggests a relation between the gravitational theories in AdS and the conformal field theory at the boundary \cite{witten1998anti}. In this project, we will be working with four-dimensional anti-de Sitter spaces.

The anti-de Sitter space $AdS_4$ $\subset \mathbb{R}^5$ is defined by $(X_0, X_1, X_2, X_3, X_4)$ following the constraint below \cite{bayona2007anti}\footnote{Here we are working with the signature (-1,+1,+1,+1,-1).}.

\begin{equation}
-X_0^2+\sum_{i=1}^3 X_i^2-X_4^2=-L^2
\end{equation}
Here, $L$ is a real-valued number referred to as the AdS length, characterizing the scale of the curvature. Hence, the metric is expressed by

\begin{equation}\label{A1}
    ds^2=-d X_0^2+d X_1^2+d X_2^2+d X_3^2-d X_4^2. 
\end{equation}\

To see that the space is conformally flat, working in terms of another set of coordinates is often more convenient - namely, the Poincaré coordinates. Consider the coordinate transformation $\left(X_0, X_1, X_2, X_3, X_4\right) \longrightarrow\left(t, r, x_1, x_2\right)$ to get the Poincaré patch \cite{bayona2007anti}:

\begin{equation}
\begin{aligned}
    &X_0=\frac{1}{2 r}\left(1+r^2\left(L^2+\vec{x}^2-t^2\right)\right)\\
    &(X_4, X_1, X_2)=L r (t, x_1, x_2)\\
    & X_3=\frac{1}{2 r}\left(1-r^2\left(L^2-\vec{x}^2+t^2\right)\right)
\end{aligned}
\end{equation}
where $\vec{x}=\left(x_1, x_2\right)$
and the new coordinates $(t,r,x_1,x_2)$ take the range of values\\ $
-\infty \leq x_1, x_2, t \leq \infty
$, $0 < r < +\infty$. The Poincaré patch represents only a subset of the whole AdS manifold but simplifies the analysis of certain physical scenarios\cite{bayona2007anti}.

Rewriting the metric \ref{A1} after this reparameterization gives the expression

\begin{equation}
    ds^2 = L^2\left(\frac{d r^2}{r^2}+r^2\left(-d t^2+d x_1^2+d x_2^2\right)\right).
\end{equation}

The metric can be further simplified by inverting the radial coordinate $r=\frac{1}{z} \Rightarrow d r=-\frac{1}{z^2} d z$.
So z takes values in the $0 < z < + \infty$ range. The limit $z=0$ is often called the conformal boundary, and
 $z \rightarrow \infty$ the bulk interior of AdS. The bulk is generally where gravitational dynamics like those of black holes occur, and the boundary is where the dual CFT resides. When we finally write the metric in the z coordinate, we obtain\cite{bayona2007anti}
\footnote{For this dissertation, we have adopted the (-1,+1,+1,+1) signature.}

\begin{equation}\label{AdS metric}
    ds^2 =\frac{L^2}{z^2}\left(-d t^2+d z^2+d x_1^2+d x_2^2\right). 
\end{equation}

Equation \ref{AdS metric} clearly shows that the $AdS$ metric(we have shown this for $AdS_4$ specifically) is manifestly conformally flat and is described by the conformal factor $L/z$. This suggests that the twistor constructions for flat space can be adapted to AdS by appropriate rescaling.

\begin{equation}
    ds^2 =\Omega^2(z) d s_M^2 \\
\Rightarrow \Omega(z) =\frac{L}{z}=\frac{1}{k^{\prime} z} 
\end{equation}
Here, we have denoted $k^{\prime} = 1/L$. Therefore, the metric tensor $g_{\mu\nu}$ is simply the flat space Minkowski metric scaled by the conformal factor

\begin{equation}
    g_{\mu v}=\Omega(z)^2 \eta_{\mu v}
\end{equation}

where $\eta_{\mu \nu}=\operatorname{diag}(-1,1,1,1)$ for coordinates $(t,x_1,x_2,z)$.

In conclusion, we have the conformally coupled wave equations and solutions:

\begin{equation}
\begin{aligned}
    &(\square + R/6 )\phi_{AdS_4} = 0 \\
    & \phi(x)_{AdS_4} =\left. k^{\prime}z \int_X\langle\lambda d \lambda\rangle f(Z)\right|_X.
\end{aligned}
\end{equation}
One may calculate the Ricci scalar and the cosmological constant from the metric tensor. For $AdS_n$, these are given by \cite{monge2018geometry}:

\begin{equation}
    R_{AdS_n} = - \frac{n(n-1)}{L^2}, \quad \Lambda = \frac{R(n-2)}{2n}.
\end{equation}
So in 4 dimensions(and setting L=1), we get $R = -12$ and $\Lambda = -3$.

\subsubsection{de-Sitter Spaces}

However, the de Sitter space, which is also a solution of Einstein's field equation, has a positive Ricci curvature.
The de-Sitter space $dS_4$ is very similarly defined as a subspace of $\mathbb{R}^5$ by

\begin{equation}
    dS_4 \subset \mathbb{R}^5 \ni\left(X_0, X_1, X_2, X_3, X_4\right)
\end{equation}

following the condition\cite{birrell1984quantum}

\begin{equation}
X_0^2-X_1^2-X_2^2-X_3^2-X_4^2=-L^2.
\end{equation}

We wish to change the coordinates to $(t, \vec{x})$ via transformations\cite{birrell1984quantum}

\begin{equation}
\begin{aligned}
    &X_0=L \sinh \left(\frac{t}{L}\right)+\frac{1}{2 L} e^{t / L}|\vec{x}|^2 \\
    & X_4=L \cosh \left(\frac{t}{L}\right)-\frac{1}{2 L} e^{t / L}|\vec{x}|^2\\
    &X_i=e^{t / L} x_i , \quad i=1,2,3. 
\end{aligned}
\end{equation}
where $-\infty<t, x_i<\infty$ covers $X_0+X_4>0$. We call the conformal time $\tau=-L e^{-t / \alpha}$ taking values $-\infty<\tau<0$. This gives us the metric

\begin{equation}
ds^2=\frac{L^2}{\tau^2}\left[d \tau^2-\sum_{i=1}^3\left(d x^i\right)^2\right] \\
=\frac{1}{\left(i k^{\prime} \tau\right)^2}\left[-d \tau^2+\sum_{i=1}^3\left(d x^i\right)^2\right].
\end{equation}
Hence, now, the conformal factor is just a change in variable $\Omega=\Omega(\tau)=\frac{1}{i k^{\prime} \tau}$ (we have again taken $k^{\prime}=\frac{1}{L}$). So our solution to the wave equation in $dS_4$ becomes

\begin{equation}
    \phi(x)_{dS_4} =\left. ik^{\prime}\tau \int_X\langle\lambda d \lambda\rangle f(Z)\right|_X.
\end{equation}

\section{The infinity twistor and contact form for $AdS_4$}

The infinity twistor $I_{AB}$ is crucial to define conformal structures in twistor space\cite{adamo2013twistor}. Its presence in integral formulae ensures the field transforms correctly under conformal rescaling. Hence, we intend to write the Penrose integral formula in terms of the contact form $\tau  = I_{A B} Z^A d Z^B$, an entity defined using the infinity twistor\cite{bittleston2024ads4}, as

\begin{equation}
    \phi(x)  =\int_X \left.\tau f(Z)\right|_X
\end{equation}
where the infinity tensor $I_{A B}$ is a skew-symmetric bitwistor. By expressing the Penrose integral in terms of $\tau$, we explicitly manifest the geometric role of the infinity twistor in twistor space.

In conformally flat spaces, we know that the metric expressed through bitwistors $X^{AB} = Z_1^{[A}Z_2^{B]}$ is
\begin{equation}
    d s^2=\frac{\epsilon_{A B C D} d X^{A B} d X^{C D}}{\left(I_{A B} X^{A B}\right)^2}=\frac{\left\langle\lambda_1 \lambda_2\right\rangle^2 d x^{\alpha \dot{\alpha}} d x_{x \alpha \dot{\alpha}}}{\left(I_{A B} X^{AB}\right)^2}
\end{equation}
where $Z_1^A$ and $Z_1^A$ are twistors of the form $Z_1^A = (\mu_1^{\dot{\alpha}},\lambda_{1 \alpha})$ and $Z_2^B = (\mu_2^{\dot{\beta}},\lambda_{2 \beta})$. The term $\left(I_{A B} X^{AB}\right)^2$ accounts for the conformal weight in the metric and clarifies behaviour near the boundary. Comparing it with equation \ref{CCWE solution} we infer the conditions on $I_{A B}$ :

\begin{enumerate}
    \item $I_{A B} X^{A B}=0$ gives the conformal boundary of the spacetime. 
    \item $\left|I_{A B} X^{AB}\right|=\left|\Omega\left\langle\lambda_1 \lambda_2\right\rangle\right|$
\end{enumerate}
to obtain our desired form of $\phi(x)$ in terms of $\tau$. The conditions of $I_{AB}$ are crucial to deducing associated twistor functions in terms of their properties of conformal scaling through twistor space and their behaviour near the boundary.

Consider the Poincaré patch in $AdS_4$. Fix a constant vector \cite{bittleston2024ads4} $z^{\alpha\dot{\alpha}}:=o^\alpha \overline{o}^{\dot{\alpha}}-\iota^\alpha \overline{\iota}^{\dot{\alpha}}$ of length $\sqrt{2}$.
Using $z:=x^{\alpha \dot{\alpha}} z_{\alpha \dot{\alpha}} / \sqrt{2}$, we can define 

\begin{equation}
    \mu^\alpha = z_{\dot{\alpha}}^\alpha \mu^{\dot{\alpha}} \Rightarrow \mu^\alpha = z_{\dot{\alpha}}^{\alpha} x^{\beta \dot{\alpha}} \lambda_\beta\quad.
\end{equation}
Choosing this specific constant vector $z^{\alpha\dot{\alpha}}$ in the Poincaré patch allows us to simplify spinor expressions and isolate z-directional dependence. By eliminating dotted indices, we express the twistor as $\tilde{Z}^A=\left(\mu^\alpha, \lambda_\alpha\right)$. Using these coordinates, we propose the infinity twistor \footnote{This form of the matrix corrects the one given in article \cite{bittleston2024ads4}}

\begin{equation}
    I_{A B}=\frac{k^{\prime}}{2 \sqrt{2}}\left(\begin{array}{cc}0 & \delta_\alpha^\beta \\ -\delta_\beta^\alpha & 0\end{array}\right).
\end{equation} \label{Infinity twistor}

From the above, the contact form(normalized to 2 due to the modified twistor coordinates in the Poincaré patch) evaluates to 

\begin{equation}
\begin{aligned}
    \tau & = 2I_{A B} \tilde{Z}^A \tilde{dZ}^B=2I_{A B}\left(\begin{array}{cc}
\mu^\alpha d \mu^\beta & \mu^\alpha d \lambda_\beta \\
\lambda_\alpha d \mu^\beta & \lambda_\alpha d \lambda_\beta
\end{array}\right) \\
    &=\frac{k^{\prime}}{ \sqrt{2}}\left(\delta_\alpha^\beta \mu^\alpha d \lambda_\beta-\delta_\beta^\alpha \lambda_\alpha d \mu^\beta\right) \\
    &=\frac{k^{\prime}}{\sqrt{2}}[\langle\mu d \lambda\rangle-\langle d \mu \lambda \rangle].
\end{aligned}
\end{equation}
By explicitly computing the contact form, we can confirm that the proposed form of $I_{AB}$ correctly reproduces the twistor integral representation of the field. Hence, we proceed to postulate

\begin{equation}
    \phi=\left.\int_{\tilde{X}} \tau f(\tilde{Z})\right|_{\tilde{X}}
\end{equation}
where $\tilde{X}$ is obtained after reparameterization.

\begin{equation}
\begin{aligned}
\phi(x) &= \frac{k^{\prime}}{\sqrt{2}} \int_{\tilde{X}}\left(\mu^\alpha d \lambda_\alpha - d \mu^\alpha \lambda_\alpha\right) f(\tilde{Z}) \Big|_{\tilde{X}} \\
&= \frac{k^{\prime}}{\sqrt{2}} \int_{\tilde{X}} z_{\dot{\alpha}}^\alpha x^{\beta \dot{\alpha}}(\lambda_\beta d \lambda_\alpha - d\lambda_\beta \lambda_\alpha) f(\tilde{Z})_{\tilde{X}}
\end{aligned}
\end{equation}
Now notice that we can use the property $(\lambda_\beta d \lambda_\alpha - d\lambda_\beta \lambda_\alpha)= \epsilon_{\beta\alpha}\langle\lambda d\lambda\rangle$. Hence, in the above expression, we take out the epsilon to lower the undotted index on $z_{\dot{\alpha}}^\alpha$. 
\begin{equation}
\begin{aligned}
\phi(x) &= k^{\prime} \int_{\tilde{X}}  \frac{z_{\beta \dot{\alpha}} x^{\beta \dot{\alpha}}}{\sqrt{2}} \langle\lambda  d \lambda \rangle f(\tilde{Z}) \Big|_{\tilde{X}} \\
&= k^{\prime} z \int_{\tilde{X}} \lambda^\alpha d \lambda_\alpha f(\tilde{Z}) \Big|_{\tilde{X}}.
\end{aligned}
\end{equation}
Therefore, our proposed infinity twistor in equation \ref{Infinity twistor} is the appropriate choice. The $\phi(x)$ integral shows that the scalar field on spacetime depends on the projection $z$. We will now check that it satisfies the two conditions on $I_{AB}$ mentioned earlier.

Recall that a point in spacetime $x \in M$ corresponds to a bitwistor $X^{A B}$ by the intersection of two lines $Z_1 $ and $ Z_2$. Hence
$$
X^{A B}=Z_1^{[A} Z_2^{B]}
.$$
Since we have adopted the notation, $\tilde{Z}$ for twistors, let us rewrite the above bitwistor as

\begin{equation}
\tilde{X}^{A B}=\tilde{Z}_1^{[A} \tilde{Z}_2^{B]}
\end{equation}
where $\tilde{Z}^A=\left(\mu^\alpha, \lambda_\alpha\right)$. Note that we shall continue to use this notation in this section to maintain consistency with the contact form.
Assuming $\tilde{Z}_1, \tilde{Z}_2$ are on the same line, one can evaluate the product 

\begin{equation}
    \begin{aligned}
        \vec{Z}_1^A \tilde{Z}_2^B
        &=
        \begin{pmatrix}
            \mu_{1}^{\alpha}\mu_{2}^{\beta}
            & \mu_{1}^{\alpha}\lambda_{2\beta} \\
            \lambda_{1\alpha}\mu_{2}^{\beta}
            & \lambda_{1\alpha}\lambda_{2\beta}
        \end{pmatrix}
    \end{aligned}
\end{equation}

\begin{equation}
=\left(\begin{array}{lc}
z_{\dot{\alpha}}^\alpha x^{\gamma \dot{\alpha}} \lambda_{1 \gamma} z_{\dot{\beta}}^\beta x^{\rho \dot{\beta}} \lambda_{2 \rho} & z_{\dot{\alpha}}^\alpha x^{\gamma \dot{\alpha}} \lambda_{1 \gamma} \lambda_{2 \beta} \\
z_{\dot{\beta}}^\beta x^{\rho \dot{\beta}} \lambda_{1 \alpha}\lambda_{2 \rho}  & \lambda_{1 \alpha} \lambda_{1 \beta}
\end{array}\right).
\end{equation}
Hence, the commutator takes the form

\begin{equation}
\begin{aligned}
& \tilde{Z}_1^{[A} \tilde{Z}_2^{B]}= \\
& \left(\begin{array}{cc}
z_{\dot{\alpha}}^\alpha z^{\beta}_{\dot{\beta}} x^{\gamma \dot{\alpha}} x^{\rho \dot{\beta}}\left(\lambda_{1 \gamma} \lambda_{2 \rho}-\lambda_{1 \rho} \lambda_{2 \gamma}\right) & z_{\dot{\alpha}}^\alpha x^{\gamma\dot{\alpha}}\left(\lambda_{1 \gamma} \lambda_{2 \beta}-\lambda_{1 \beta} \lambda_{2 \gamma}\right) \\\
z_{\dot{\beta}}^\beta x^{\rho \dot{\beta}}\left(\lambda_{1 \alpha} \lambda_{2 \rho}-\lambda_{1 \rho} \lambda_{2 \alpha}\right) & 
\lambda_{1 \alpha} \lambda_{2 \beta}-\lambda_{1 \beta} \lambda_{2 \alpha}
\end{array}\right). \\
\end{aligned}
\end{equation}

The notation we are using here is $ \lambda_{1 \alpha}=\binom{\lambda_{1(1)}}{\lambda_{1(2)}} $. Consider the expression $\lambda_{1 \alpha} \lambda_{2 \beta}-\lambda_{1 \beta} \lambda_{2 \alpha}$. This is antisymmetric in $\alpha$ and $\beta$. Hence, it must be proportional to $\epsilon_{\alpha\beta}$. The constant of proportionality is simply the inner product of the two spinors, which is given by 

\begin{equation}
    \left\langle\lambda_1 \lambda_2\right\rangle=\lambda_1{ }^\alpha \lambda_{2 \alpha}=\epsilon^{\alpha \beta} \lambda_{1 \beta} \lambda_{2 \alpha}
    =\lambda_{(1)} \lambda_{2(2)}-\lambda_{1(2)} \lambda_{2(1)}. 
\end{equation}

So we obtain

\begin{equation}
    \lambda_{1 \alpha} \lambda_{2 \beta}-\lambda_{1 \beta} \lambda_{2 \alpha}=\left\langle\lambda_1 \lambda_2\right\rangle \epsilon_{\alpha \beta}.
\end{equation}

This gives us the bitwistor matrix form for our new twistor coordinates. 

\begin{equation}
    \Rightarrow \quad \tilde{Z}_1^{[A} \tilde{Z}_2^{B]}=\left\langle\lambda_1 \lambda_2\right\rangle\left(\begin{array}{cc}
z_{\dot{\alpha}}^\alpha z_{\dot{\beta}}^\beta x_{\rho}^{\dot{\alpha}} x^{\dot{\beta} \rho} & z_{\dot{\alpha}}^\alpha x_\beta^{\dot{\alpha}} \\
-z_{\dot{\beta}}^\beta x_\alpha^{\dot{\beta}} & \epsilon_{\alpha \beta}
\end{array}\right). 
\end{equation}

We may also use the fact that $x_\rho^{\dot{\alpha}} x^{\rho \dot{\beta}}=\frac{1}{2} x^2 \epsilon^{\dot{\alpha} \dot{\beta}}$ to simplify our expression further

\vspace{-5 mm}
\begin{equation}
\begin{aligned}
\Rightarrow \quad \tilde{X}^{A B}=\left\langle\lambda_1 \lambda_2\right\rangle\left(\begin{array}{cc}
\frac{\epsilon^{\dot{\alpha}\dot{\beta}}}{2} z_{\dot{\alpha}}^\alpha z_{\dot{\beta}}^\beta x^2 & z_{\dot{\alpha}}^\alpha x_\beta^{\dot{\alpha}} \\
-z_{\dot{\beta}}^\beta x_\alpha^{\dot{\beta}} & \epsilon_{\alpha \beta}
\end{array}\right).
\end{aligned}
\end{equation}

The result obtained is similar to that of \cite{adamo2013twistor}, but now includes the extra fixed factor $z_{\alpha\dot{\alpha}}$ that accounts for the. Therefore, we can now confirm whether the infinity twistor previously defined gives the boundary conditions in terms of the bitwistor. Contracting the two quantities, we find that: 

\begin{equation}
    \begin{aligned}
& I_{A B}=\frac{k^{\prime}}{2\sqrt{2}}\left(\begin{array}{cc}
0 & \delta_\alpha^\beta \\
-\delta_\beta^\alpha & 0
\end{array}\right), \\
& I_{A B} \tilde{X}^{A \beta}=\frac{k^{\prime}}{2 \sqrt{2}}\left\langle\lambda_1 \lambda_2\right\rangle\left[\begin{array}{l}
\delta_\alpha^\beta z_{\dot{\alpha}}^\alpha x_\beta^{\dot{\alpha}} + \delta_\beta^\alpha z_{\dot{\beta}}^\beta x^{\dot{\beta}}_\alpha
\end{array}\right].
\end{aligned}
\end{equation}
Using $z_{\dot{\beta}}^\alpha x_\alpha^{\dot{\beta}}=z \sqrt{2}$, we get 

\begin{equation}
    I_{A B} \tilde{X}^{A \beta} =k^{\prime} z\left\langle\lambda_1 \lambda_2\right\rangle
\end{equation}
which is exactly what one would expect. The expression implies 

i) $I_{A B} \tilde{X}^{A B}=0 \Rightarrow z=0$ (conformal boundary) and \\ii) $ds^2=\frac{dx^{\alpha \dot{\alpha}} dx_{\alpha \dot{\alpha}}}{\left(k^{\prime} z\right)^2}$.\\

So $I_{A B}=\frac{k^{\prime}}{2\sqrt{2}}\left(\begin{array}{cc}0 & \delta_\alpha^\beta \\ -\delta_\beta^\alpha & 0\end{array}\right)$ satisfies all
 criteria as the correct choice of an infinite twister. This is exactly the bitwistor discussed by Bala, Jain, K.S., Mazumdar, and Singh in 2025 \cite{bala20253d}, defining conformal field theories in twistor space. They proposed that this bitwistor can raise or lower twistor indices. We shall do that in Chapter 4 when we lower the index of the conformal generators in twistor space.

\chapter{Constructing massive solutions of $AdS_4$}

\section{Existence conditions for mass ladder operators}

A vector $\zeta^\nu$ is said to be a closed conformal killing vector(CCKV) on an n-dimensional conformally flat spacetime (M, $g_{\mu\nu}$) if it satisfies \cite{cardoso2017mass}

\begin{equation}\label{CCKV 1}
    \nabla_{\mu}\zeta_{\nu} = Qg_{\mu\nu},
\end{equation} 
\begin{equation}\label{CCKV 2}
    Q = \frac{1}{n}\nabla_{\mu}\zeta^{\mu}.
\end{equation}
Furthermore, if $\zeta^\nu$ is a CCKV such that it is an eigenvalue of the Ricci tensor 

\begin{equation}\label{condition}
    R_{\nu}^{\mu} \zeta^\nu = \chi (n-1) \zeta^\mu
\end{equation} 
(where $\chi$ is a parameter), then $\exists$ mass ladder operators labeled by parameter k defined by \cite{cardoso2017mass}

\begin{equation}
    D_k \equiv \mathcal{L}_{\zeta} - kQ.
\end{equation}
This additional condition ensures that $\zeta^\nu$
is an eigenvector of the Ricci tensor, introducing a parameter $\chi$, which will later influence the structure of the massive solutions. Given the operator

\begin{equation}
    \hat{H}_k = \square+\chi k(k+n-1).
\end{equation}
The mass ladder operator ensures \cite{cardoso2017mass}

\begin{equation}
    \hat{H}_{k+1} D_k \phi_k \equiv \hat{H}_{k+1} \phi_{k+1} = 0.
\end{equation}

We wish to use this system to generate higher mass solutions starting from zero rest mass equations in conformally flat space. By applying the mass ladder operators on the zero rest mass solution, which we shall denote as $\phi_k$, we can find the eigenvectors of $\hat{H}_k$ in integer increments of k. The parameter k controls the mass level of the resulting field. It is important to note, however, that we obtain only a certain subset of massive solutions in conformally flat space by the action of the mass-ladder operators.

\section{Action of Mass ladder operators in $AdS_4$}

In $A d S_n$, there are $n+1$ CCKVs such that equations \ref{CCKV 1}, \ref{CCKV 2} and \ref{condition} are satisfied \cite{cardoso2017mass}. Furthermore, in $AdS_n$, the Ricci tensor has a constant negative curvature proportional to the metric. This feature makes it a suitable and convenient setting for the existence of closed conformal Killing vectors satisfying the equation \ref{condition}

\begin{equation}
    R_{\mu^{\prime} \nu}=-(n-1) g_{\mu^{\prime} \nu}.
\end{equation}

We can easily evaluate the eigenvalue $\chi$ by

\begin{equation}
    \Rightarrow R_\nu^\mu \xi^\nu=-(n-1)\zeta^\mu \\
    \Rightarrow  \chi=-1 .
\end{equation}

 So the operator $\hat{H}_k$ in $A d S_4$ simplifies to

\begin{equation}
     \hat{H}_k  =\square-k(k+3).
\end{equation}

At k $ = \frac{-3 \pm \sqrt{9-2 R/3}}{2}$, $\hat{H}_k$ takes the form

\begin{equation}
    \hat{H}_k=\square+\frac{R}{6}
\end{equation}

which is the conformally coupled wave equation. Hence, we can write 

\begin{equation}
    \hat{H}_k \phi_k=0
\end{equation}

for 

\begin{equation}
    \phi_k(x)=\left.{k^{\prime} z} \int_X\langle\lambda d \lambda\rangle f(Z)\right|_X 
\end{equation}

where $Z=\left(\mu^{\dot{\alpha}}, \lambda_\alpha\right)$. Do note that in $AdS_4$, we can plug in $L=1 \Rightarrow k' =1, R =-12 $ and  k $ = \frac{-3 \pm \sqrt{17}}{2}$. The mass ladder operator computed radially is given by the expression \cite{cardoso2017mass}

\begin{equation}
    D_{-1, k} = r^2 \partial_r - kr.
\end{equation}
Here, the index -1 simply labels the choice of CCKV being used. For our purposes, we substitute $z = 1/r$.

\begin{equation}
    D_{-1, k} =-\left(\partial_z+\frac{k}{z}\right)
\end{equation}

Let us now explore the field equations and corresponding solutions this specific ladder operator generates. The lowest mass we can compute would be obtained from $\hat{H}_{k+1}$ by

\begin{equation}
    \hat{H}_{k+1} D_{-1, k} \phi_k=0
\end{equation}
where $\hat{H}_{k+1}$ was obtained iteratively as 

\begin{equation}
    \hat{H}_{k+1} =\square-(k+1)(k+4). 
\end{equation}
Recall that the above operator can act on $\phi_k$ only at k $ = \frac{-3 \pm \sqrt{17}}{2}$ since $\phi_k$ is defined as the lowest order solution in k. Substituting our value of k and denoting $ m^2 = 17$, $\hat{H}_{k+1}$ is expressed as 



\begin{equation}
    \hat{H}_{k+1} =\square-1 \mp m-2=\square-1 \mp \sqrt{17}-2.
\end{equation}
At k+2, we get a very similar expression.

\begin{equation}
    H_{k+2} =\square-4 \mp 2 \sqrt{17}-2
\end{equation}
Moreover, as we progress to higher increments in k, we notice a simple pattern for the discrete jumps in masses. 

\begin{equation}
    H_{k+n} =  \square - M(n)
\end{equation}

where 

\begin{equation}
    M(n) =  n^2 \pm n\sqrt{17} +2\quad.
\end{equation}
Hence, we observe that our method provides us solutions for masses equal to M(n), where n is a whole number. In $dS_4$, $R = 12$, and we obtain the same spectra  $M(n) =  n^2 \pm n\sqrt{17} +2$.

Let us now evaluate the first massive solution in $AdS_4$ by acting $D_{-1, k}$ on the massless solution $\phi_k$.

\begin{equation}
    \phi_{k+1}=D_{-1, k} \phi_k 
\end{equation}

\begin{equation}
    \phi_{k+1} = (-1)\left.(\partial_z+\frac{k}{z}\right)\left.{k^{\prime} z} \int_X\langle\lambda d \lambda\rangle f(Z)\right|_X 
\end{equation}

Let us denote $I = \int_X\langle\left.\lambda d \lambda\rangle f(Z)\right|_X$, and express our solutions in terms of I and its derivatives. We shall compute the integral I later, as it might be interesting to observe if there is any general expression for higher-order solutions. Therefore, we see that $\phi_{k+1}$ is evaluated as

\begin{equation}
    \phi_{k+1} =(-1) k^{\prime}\left[(1+k) I+z \partial_z I\right].
\end{equation}

At the second iteration in k, our computations reveal derivatives up to order two:

\begin{equation}
    \phi_{k+2}=D_{-1, k+1} \phi_{k+1},     
\end{equation}

\begin{equation}
   \phi_{k+2} =(-1)^2 k^{\prime}\left[\frac{(k+1)(k+1)}{z} I+(3+2 k) \partial_z I + z \partial_z^2 I \right].
\end{equation}
Hence, at nth order, we find that the general expression for $\phi_{k+n}$ has derivatives of integrals up to order n accompanied by a power of z and a multiplicative factor $f_{m,n}$.

\begin{equation}\label{general solution}
    \phi_{k+n}(x)=(-1)^n k^{\prime}\left[\frac{f_{0,n}(k)}{z^{n-1}} I+\frac{f_{1,n}(k)}{z^{n-2}} \partial z I\right. \\
 \left.+\ldots f_{n-1,n}(k) \partial_z^{n-1} I+z f_{n,n}(k) \partial_z^n I\right] 
\end{equation} 
For the multiplicative factor $f_{m,n}(k)$, n refers to the mass level of the field $\phi_{k+n}$ and $m$ refers to the coefficient running from 0 to n. We observed that the multiplicative factors were predictable. Some of them are:

\begin{equation}
    f_{0,n}(k)=k+1 \text { for } n \neq2, \quad f_0(2) = (k+1)^2;
\end{equation}
    
\begin{equation}
    f_{1,n}(k) = (k+n-1)f_{1,n-1}(k) + f_{0,n-1}(k);
\end{equation}

\begin{equation}
    f_{n-1,n}(k)=n k+\left(\frac{n^2+ n}{2}\right) \text { for } n \geqslant 2;
\end{equation}

\begin{equation}
    f_{n,n}(k)=1 \quad \forall \quad n.
\end{equation}

The relations in the coefficients $f_{m,n}(k)$ provide a systematic way to predict the behaviour of the higher-order solutions without directly computing each one. These multiplicative factors are especially useful to approximate behaviour in certain limits. For example in the Bulk interior of $AdS_4$, parameterized by the limit $z \rightarrow+\infty$, (for $n \geqslant 3$) the last two dominant terms dominate in equation \ref{general solution} giving 

\begin{equation} \label{bulk}
    \phi_{k+n}(x)=(-1)^n k^{\prime} \left[\left(n k+\frac{n^2+ n}{2}\right) \partial_z^{n-1} I +z \partial_z^n I \right].
\end{equation}
And as we approach the boundary $ z \rightarrow 0 $, we expect the first term to be the main contributing factor.

\begin{equation} \label{boundary}
    \phi_{k+n}(x)=(-1)^n \frac{k^{\prime}(k+1)}{z^{n-1}} I
\end{equation}
Hence, we can now write down all higher-order massive solutions in the bulk and boundary with only a few terms in I and its derivatives. However, we have yet to compute the derivatives I. This is a simple exercise in twistor algebra, as elucidated below.

Computing the first order derivative of $I$ :-
\begin{equation}
    \partial_z I=\left.\partial_z \int_X\langle\lambda d \lambda\rangle f(Z)\right|_X
\end{equation}
where $Z=\left(\mu^{\dot{\alpha}}, \lambda_\alpha\right)$. To make sense of the above expression, one must first translate $ \partial_z$ into spinor language. Recall that the spacetime coordinates $x^a$ are written in spinor indices using the Pauli matrices as below.

\begin{equation}
x^{\alpha \dot{\alpha}}  =\frac{\sigma_a^{\alpha \dot{\alpha}}}{\sqrt{2}} x^a 
\end{equation}
Since we have been using Poincaré coordinates, we shall set 

\begin{equation}
    x^a = \left(t, x_1, x_2, z\right)
\end{equation}

\begin{equation}
    \Rightarrow x^{\alpha \dot{\alpha}} =\frac{1}{\sqrt{2}}\left(\begin{array}{cc}
t+z & x_1-i x_2 \\
x_1+i x_2 & t-z
\end{array}\right).
\end{equation}
The indices are lowered using standard 2-D Levi-Civita tensors, giving the following expressions.

\begin{equation}
    x_{\alpha \dot{\alpha}}  =\epsilon_{\beta \alpha} x^{\beta \dot{\beta}} \epsilon_{\dot{\beta} \dot{\alpha}} 
\end{equation}

\begin{equation}
    =\left(\begin{array}{cc}
0 & 1 \\
-1 & 0
\end{array}\right) \frac{1}{\sqrt{2}}\left(\begin{array}{cc}
t+z & x_1-i x_2 \\
x_1+i x_2 & t-z
\end{array}\right)\left(\begin{array}{cc}
0 & 1 \\
-1 & 0
\end{array}\right)^{\top}
\end{equation} 

\begin{equation}
    =\frac{1}{\sqrt{2}}\left(\begin{array}{cc}
t-z & -\left(x_1+i x^2\right) \\
-x_1+i x_2 & t+z
\end{array}\right) 
\end{equation}

\begin{equation}
    \partial_z  =\frac{\partial}{\partial z}=\frac{\partial x_{\alpha \dot{\alpha}}}{\partial z} \frac{\partial}{\partial x_{\alpha \dot{\alpha}}}
\end{equation}
Hence, we can finally write the partial derivative along z in using the spinor derivative:

\begin{equation}
    \frac{\partial x_{\alpha \dot{\alpha}}}{\partial z}  =\frac{1}{\sqrt{2}}\left(\begin{array}{cc}
-1 & 0 \\
0 & 1 \\ 
\end{array}
\right) =-\frac{1}{\sqrt{2}} \sigma_3
\end{equation}

\begin{equation}
    \Rightarrow \partial_z  =\frac{-1}{\sqrt{2}}\left(\sigma_3\right)_{\alpha \dot{\alpha}} \frac{\partial}{\partial x_{\alpha \dot{\alpha}}}.
\end{equation}
Interestingly, $\sigma_{3\alpha \dot{\alpha}}$ is expressible in terms of another quantity previously mentioned - namely, the auxiliary vector $z_{\alpha \dot{\alpha}}$. We notice from the formula

\begin{equation}
z = \frac{x^{\alpha \dot{\alpha}} z_{\alpha \dot{\alpha}}}{\sqrt{2}}
\end{equation}
that $x^{\alpha \dot{\alpha}}$ can be expanded in the Pauli matrices. 

\begin{equation}
\begin{aligned}
z &= \frac{(\sigma_{a}^{\alpha \dot{\alpha}}) x^{a} z_{\alpha \dot{\alpha}}}{2} \\
\Rightarrow 2z  &= (\sigma_{a}^{\alpha \dot{\alpha}}) x^{a} z_{\alpha \dot{\alpha}}
\end{aligned}
\end{equation}

This implies that the two matrices are equivalent. 

\begin{equation}
z_{\alpha \dot{\alpha}} = \left(\sigma_{3}\right)_{\alpha \dot{\alpha}}
\end{equation}

Therefore, the derivative along z is simply

\begin{equation}
    \partial_z  = \frac{-1}{\sqrt{2}} z_{\alpha \dot{\alpha}} \frac{\partial}{\partial x_{\alpha \dot{\alpha}}}.
\end{equation}

By converting the spacetime derivative to a spinor derivative, we achieve a more elegant and convenient form for the subsequent integration and differentiation steps. One will also notice that this significantly simplifies our calculations as it is now very similar to the flat space calculations in \cite{adamo2013twistor}. We will, however, explicitly show it in the case of the first-order derivative due to the emergence of an extra factor in the final solution. Writing $\partial^{\alpha \dot{\alpha}}$ as $\frac{\partial}{\partial x_{\alpha \dot{\alpha}}}$, we proceed to find

\begin{equation}
    \partial^{\alpha \dot{\alpha}} \int_X\langle\lambda d \lambda\rangle f\left(\mu^{\dot{\alpha}}, \lambda_\alpha\right) 
\end{equation}

\begin{equation}
    =\int_X\langle\lambda d \lambda\rangle \frac{\partial}{\partial x_{\alpha \dot{\alpha}}} f\left(\mu^{\dot{\alpha}}, \lambda_\alpha\right) .
\end{equation}
To compute the derivative along $f$, we first notice that $f$ can be expressed purely in terms of $\mu^{\dot{\alpha}}$ due to the incedence relations\cite{adamo2013twistor}

\begin{equation} 
  \mu^{\dot{\alpha}}=x^{\alpha \dot{\alpha}} \lambda_\alpha=\varepsilon^{\alpha \beta} \epsilon^{\dot{\alpha} \dot{\beta}} x_{\beta \dot{\beta}} \lambda_\alpha \quad,
\end{equation}

\begin{equation}
   \partial^{\alpha \dot{\alpha}} \int_X\langle\lambda d \lambda\rangle f\left(\mu^{\dot{\alpha}}, \lambda_\alpha\right) =\int_X\langle\lambda d \lambda\rangle \frac{\partial \mu^{\dot{\alpha}}}{\partial x_{\alpha \dot{\alpha}}} \frac{\partial f}{\partial \mu^{\dot{\alpha}}}
\end{equation}
ultimately resulting in the appearence of an additional $\lambda^{\alpha}$ variable

\begin{equation}
    \partial_z I=  \frac{-1}{\sqrt{2}}\left.\int_X\langle\lambda d \lambda\rangle z_{\alpha \dot{\alpha}} \lambda^\alpha \frac{\partial f}{\partial \mu_{\dot{\alpha}}}\right|_X.
\end{equation}
We can now use the fact that $z_{\alpha \dot{\alpha}}$ removes the dotted index in $\mu_{\dot{\alpha}}$ while scaling by $\sqrt{2}$ to obtain

\begin{equation}
    \partial_z I=  - \left.\int_{\tilde{X}}\langle\lambda d \lambda\rangle\ \lambda^\alpha \frac{\partial f}{\partial \mu^{\alpha}}\right|_{\tilde{X}}.
\end{equation}
Consider now the second derivative: 

\begin{equation}
    \begin{gathered}
\partial_z^2 I= \left(\frac{-1}{\sqrt{2}}\right)^2 \int_{X}\langle\lambda d \lambda\rangle z_{\alpha \dot{\alpha}}z_{\beta \dot{\beta}}  \frac{\partial}{\partial x_{\beta \dot{\beta}}}\left(\lambda^\alpha \frac{\partial f}{\partial \mu_{\dot{\alpha}}}\right) \\
= \left(\frac{-1}{\sqrt{2}}\right)^2\int_{X}\langle\lambda d \lambda\rangle z_{\alpha \dot{\alpha}}z_{\beta \dot{\beta}} \left[\left(\frac{\partial}{\partial x_{\beta \dot{\beta}}}\lambda^\alpha\right) \frac{\partial f}{\partial \mu_{\dot{\alpha}}}+\lambda^\alpha \frac{\partial}{\partial x_{\beta \dot{\beta}}}\left(\frac{\partial f}{\partial \mu_{\dot{\alpha}}}\right)\right] \\
\end{gathered}
\end{equation}

\begin{equation}
    \frac{\partial}{\partial x_{\beta \dot{\beta}}} \lambda^\alpha=0
\end{equation}

So, the first term vanishes. Evaluating the second term, we see that

\begin{equation}
    \begin{aligned}
& \frac{\partial}{\partial x_{\beta \dot{\beta}}} \frac{\partial f}{\partial \mu_{\dot{\alpha}}}\left(x^{\gamma \dot{\gamma}} \lambda_\gamma, \lambda_\gamma\right) \\
& =\frac{\partial\left(x^{\dot{\alpha} \gamma} \lambda_\gamma\right)}{\partial x_{\beta \dot{\beta}}} \frac{\partial}{\partial \mu^{\dot{\alpha}}} \frac{\partial f}{\partial \mu_{\dot{\alpha}}} \\
& \quad= \epsilon^{\gamma\beta} \epsilon^{\dot{\alpha}\dot{\beta}}\lambda_\gamma\frac{\partial}{\partial \mu^{\dot{\alpha}}} \frac{\partial f}{\partial \mu_{\dot{\alpha}}}
& = \lambda^\beta \frac{\partial}{\partial \mu_{\dot{\beta}}}\frac{\partial f}{\partial \mu_{\dot{\alpha}}}
\end{aligned}\\.
\end{equation}

The second partial along z now evaluates to

\begin{equation}
    \begin{aligned}
&  \partial_z^2 I= (-1)^2\left.\int_{\tilde{X}}\langle\lambda d \lambda\rangle\ \lambda^{{\alpha}}\lambda^{{\beta}} \frac{\partial}{\partial \mu^{{\beta}}}\frac{\partial f}{\partial \mu^{{\alpha}}}\right|_{\tilde{X}}.
\end{aligned}
\end{equation}

It is simple to extrapolate this to higher-order derivatives, and we find that 

\begin{equation}\label{nth derivative}
\begin{aligned}
\partial_z^n I = (-1)^n \left. \int_{\tilde{X}} \langle \lambda \, d\lambda \rangle \ \lambda^{\alpha_1} \lambda^{\alpha_2} \cdots \lambda^{\alpha_n} \frac{\partial}{\partial \mu^{\alpha_n}} \frac{\partial}{\partial \mu^{\alpha_{n-1}}} \cdots \frac{\partial f}{\partial \mu^{\alpha_1}} \right|_{\tilde{X}}.
\end{aligned}
\end{equation}

This information allows us to write down the full twistor solutions in the bulk and boundaries in $AdS_4$. We do so by combining our expressions from equations \ref{bulk}, \ref{boundary} and \ref{nth derivative}. At the boundary, we have the set of massive solutions

\begin{equation} 
    \phi_{k+n}(x)=(-1)^n \left. \frac{k^{\prime}(k+1)}{z^{n-1}} \int_{\tilde{X}}\langle\lambda d \lambda\rangle f(Z)\right|_{\tilde{X}}.
\end{equation}

And at the bulk:

\begin{equation} 
    \phi_{k+n}(x)=(-1)^n k^{\prime} \left[\left(n k+\frac{n^2+ n}{2}\right) \partial_z^{n-1} I +z \partial_z^n I \right]
\end{equation}

\begin{equation}
\begin{aligned}
&= k^{\prime} \Bigg[ (-1) \left( n k +  \frac{n^2+ n}{2} \right) \left. \int_{\tilde{X}} \langle \lambda \, d\lambda \rangle \, \lambda^{\alpha_1} \lambda^{\alpha_2} \dots \lambda^{\alpha_{n-1}} \frac{\partial}{\partial \mu^{\alpha_{n-1}}} \dots \frac{\partial f}{\partial \mu^{\alpha_1}} \right|_{\tilde{X}}  \\
& \quad +  z\left. \int_{\tilde{X}} \langle \lambda \, d\lambda \rangle \, \lambda^{\alpha_1} \lambda^{\alpha_2} \dots \lambda^{\alpha_n} \frac{\partial}{\partial \mu^{\alpha_n}} \dots \frac{\partial f}{\partial \mu^{\alpha_1}} \right|_{\tilde{X}} \Bigg].
\end{aligned}
\end{equation}
To conclude, we have constructed twistor solutions for massive particles on $AdS_4$ backgrounds, imposing boundary and bulk limits.

\section{Twistorial connection to Bessel functions}

Our calculations in the previous section provide a new technique to solve the Klein-Gordon equation in $AdS_{4}$. This method has allowed us to leverage geometric insights through twistor constructions to approach scalar field equations in conformally flat curved spacetime. However, we may notice that we already know how to solve this equation in $AdS_{d+1}$\cite{benini2022brief}. The general solution structure is well documented and involves special functions such as Bessel functions due to radial symmetry on z:

\begin{equation}\label{Bessel ODE}
    \begin{aligned}
& (\square - m ^2 )\phi = 0 \\
& \Rightarrow \quad \phi\left(\vec{x}, z\right) = e^{i\vec{p}.\vec{x}} Z (|\vec{p}z|) \\
\end{aligned}
\end{equation}
where Z is a Bessel function taking the form 
\begin{equation}
    Z(u = |\vec{p}z|)=c_1 u^{3 / 2} I_{\Delta-\frac{d}{2}}(u)+c_2 u^{3 / 2} K_{\Delta-\frac{d}{2}}(u) .
\end{equation}

And $\Delta$ depends on the mass by 

\begin{equation}
    \Delta=\frac{3}{2}+\sqrt{\frac{9}{4}+m^2 L^2}.
\end{equation}
Hence, from equation \ref{Bessel ODE}, we conclude that the Bessel functions must be related to our geometric calculations for certain masses permitted by the mass-ladder operator, as seen in the previous section. This suggests a correspondence between the spectrum generated by mass-ladder operators and the functional form of Bessel modes. The work by Ahmed Sebbar and Oumar Wone hints at possible links between the Penrose transform and Bessel functions\cite{hawkins2013mathematics}. We wish to find out how they are mathematically related to our results arising from mass-ladder operators. Exploring this could lead to a more unified framework connecting harmonic analysis, twistors, and AdS geometry.

Recall that the massless field equations, to begin with, were 

\begin{equation} 
    (\square + R/6)\phi = 0
\end{equation}
which are equivalent to 

\begin{equation} \label{CCWE-2}
     (\square-k(k+3))\phi=0
\end{equation}
when k $ = \frac{-3 \pm \sqrt{17}}{2}$. Hence, when we compare \ref{CCWE-2} and \ref{Bessel ODE}, we specifically pick out m values with $-k(k+3)=-m^2$ while setting dimension d = 3 ($AdS_{d+1}$) and anti de-Sitter length L = 1. This implies that the masses which we are working with are 

\begin{equation}
    \begin{aligned}
& m^2 = M(n) \\
&= n^2 \pm n\sqrt{17} +2\quad.
\end{aligned}
\end{equation}
So, we are bothered with $\Delta$'s of the form

\begin{equation}
    \Delta_n =\frac{3}{2}+\sqrt{\frac{9}{4} + n^2 \pm n\sqrt{17} +2} \quad.
\end{equation}
Hence, we can state that

\begin{equation}\label{Bessel connection}
    \phi_{\frac{-3 \pm \sqrt{17}}{2}+n} = e^{i\vec{p}.\vec{x}} |\vec{p}z|^{3/2}\left[ c_1 I_{\Delta_n - \frac{3}{2}}(|\vec{p}z|) + c_2 K_{\Delta_n - \frac{3}{2}}(|\vec{p}z|) \right].
\end{equation}

Comparing equations \ref{Bessel connection} and \ref{general solution}, we have indicated a possible novel relationship between Bessel functions and complex projective geometry through twistor theory. It is a fascinating insight as it suggests that solutions to wave equations in AdS could be mapped to complex holomorphic functions and cohomological methods. Furthermore, this approach expands applications of the theoretical framework provided by twistor theory to incorporate mathematical properties of Bessel functions in various physical contexts. For example, it may enable new methods to interpret boundary correlators and bulk-boundary propagators in AdS/CFT.

\chapter{Closed conformal Killing vector conditions}

It would be ideal to be able to construct massive fields from the 
formula 

\begin{equation}
    \phi(x)  =\int_X \left.\tau f(Z)\right|_X.
\end{equation}
through the direct action of twistorial operators. Such a technique would enable us to write a general geometric form for the integral formula for massive particles in conformally flat spaces. Twistorial operators help encode conformal symmetries through the inherently conformal nature of twistor space, hence providing a powerful tool for analyzing field equations in curved backgrounds. This method is effective in AdS spacetime, where the geometry allows for a simple structure of conformal symmetries. Massive solutions, as we have seen, can be extracted by the action of mass ladder operators that shift masses by a conformal weight, giving us the ability to generate a tower of solutions with increasing mass by acting on a seed solution. The mass ladder operators are constructed from the Lie derivative along the closed conformal killing vectors $\zeta_\mu$ subtracted with their associated/potential functions $Q=\frac{1}{4}\nabla^\mu\zeta_\mu$ multiplied by the conformal weight k.

\begin{equation}
    D_k \equiv \mathcal{L}_{\zeta} - kQ
\end{equation}

Therefore, we aim to construct these mass ladder operators, such as the $-\partial_z$ translation operator used in the last chapter but now expressed in spinor/twistor coordinates. One must note that there is a degeneracy at each mass level since there is usually more than one independent closed Killing vector in spacetime, meaning that massive solutions are constructed by applying any combination of them. The number of closed conformal vectors in $AdS_4$ is 5\cite{cardoso2017mass}, of which one is the above translation. So, beginning with general conformal killing vectors(CKVs) on a spacetime, a subset is used to construct the mass ladder operators. We intend to find a geometric twistor condition for closed conformal killing vectors in twistor space, hence singling out the mass ladder operators. 

\section{Conformal generators in twistor space}

We know that the flat space generators of the conformal group in the twister space are:\cite{adamo2013twistor}

\begin{equation}\label{Generator}
\begin{aligned}
P_{\alpha \dot{\alpha}} &= \lambda_{\alpha} \frac{\partial}{\partial \mu^{\dot{\alpha}}}, \\
J_{\alpha \beta} &= \lambda_{(\alpha} \frac{\partial}{\partial \lambda^{\beta)}}, \\
\widetilde{J}_{\dot{\alpha} \dot{\beta}} &= \mu_{(\dot{\alpha}} \frac{\partial}{\partial \mu^{\dot{\beta}})}, \\
K^{\alpha \dot{\alpha}} &= \mu^{\dot{\alpha}} \frac{\partial}{\partial \lambda_\alpha}, \\
D &= \frac{1}{2} \left( \lambda_{\alpha} \frac{\partial}{\partial \lambda_\alpha} - \mu^{\dot{\alpha}} \frac{\partial}{\partial \mu^{\dot{\alpha}}} \right)
\end{aligned}
\end{equation}
where $P_{\alpha \dot{\alpha}}$ corresponds to translations, $J_{\alpha \beta}$ and $\widetilde{J}_{\dot{\alpha} \dot{\beta}}$ correspond to Lorentz boosts, $K^{\alpha \dot{\alpha}}$ to special conformal transformations and D to dilatations\cite{farnsworth2024scale}. These take the same form in 4-dimensional anti-de Sitter spaces, giving a maximal number of 15 conformal killing vectors\cite{batista2017spaces}\cite{farnsworth2024scale}. We shall attempt to construct them from twistor quantities. A general conformal transformation excluding the homogeneity operator $$H^A_B=\frac{1}{4}\delta^A_B Z^C\frac{\partial}{\partial Z^C} = \left( \begin{array}{cc}
\frac{1}{4}\delta^{\dot{\alpha}}_{\dot{\beta}}([\mu \frac{\partial}{\partial\mu}]+\langle\lambda\frac{\partial}{\partial \lambda}\rangle) & 0 \\
0 & \frac{1}{4}\delta_\alpha^\beta([\mu \frac{\partial}{\partial\mu}]+\langle\lambda\frac{\partial}{\partial \lambda}\rangle)
\end{array} \right)$$ is given by \cite{adamo2013twistor}

\begin{equation}
C_{B}^{A} = Z^{A} \frac{\partial}{\partial Z^{B}}-H^A_B
\end{equation}
where the twistor coordinates and derivatives are $Z^{A} = \binom{\mu^{\dot{\alpha}}}{\lambda_{\alpha}}, \quad \frac{\partial}{\partial Z^{B}} = \binom{\partial / \partial \mu^{\dot{\beta}}}{\partial / \partial \lambda_{\beta}}$ resulting in the matrix form of the conformal generator.

\begin{equation}\label{Gnerator matrix}
C_{B}^{A} = \left( \begin{array}{cc}
\mu^{\dot{\alpha}} \frac{\partial}{\partial \mu^{\dot{\beta}}} - \frac{1}{4}\delta^{\dot{\alpha}}_{\dot{\beta}}([\mu \frac{\partial}{\partial\mu}]+\langle\lambda\frac{\partial}{\partial \lambda}\rangle) & \mu^{\dot{\alpha}} \frac{\partial}{\partial \lambda_{\beta}} \\
\lambda_{\alpha} \frac{\partial}{\partial \mu^{\dot{\beta}}} & \lambda_{\alpha} \frac{\partial}{\partial \lambda_{\beta}}-\frac{1}{4}\delta_\alpha^\beta([\mu \frac{\partial}{\partial\mu}]+\langle\lambda\frac{\partial}{\partial \lambda}\rangle)
\end{array} \right)
\end{equation}
A four-by-four matrix has 15 basis elements other than the identity matrix. Hence, we observe that the above matrix form of the conformal generator contains the 15 Killing vectors in $AdS_4$. While isometries, a subset of conformal Killing vectors, correspond to rigid symmetries that preserve the metric, the general conformal Killing vectors are broader generators of transformations that preserve the conformal structure. The distinction between isometries/pure Killing vectors and non-Killing vectors is the crux of the condition on CKVs being closed. In $AdS_4$, we know that there are 10 isometries\cite{bagchi2012bms}. An easy trick to determine whether a conformal killing vector $\zeta_\mu$ is an isometry is to evaluate its potential function $Q=\frac{1}{4}\nabla^\mu\zeta_\mu$. We find that the isometries/pure killing vectors are conformal killing vectors with vanishing associated functions $Q=0$ \cite{farnsworth2024scale}. Excluding the isometries, we are left with five generators, exactly the number of closed conformal vectors we require in $AdS_4$\cite{batista2014killing}. 

Hence, we wish to find a twistor constraint on the expression \ref{Gnerator matrix} to exclude isometries. We will show this is possible by writing a contraction equation with the above conformal transformation in \ref{Gnerator matrix}. Note that in the context of (Anti) de Sitter spaces, we need to use the undotted notation in $\tilde{Z}^A$ to adapt our generators to the upper half-plane in the Poincaré patch \cite{bittleston2024ads4}. Now, we denote a general generator of conformal transformations $\tilde{C}_B^A$ causing the twistor coordinate transformation: 

\begin{equation}
\tilde{Z}^A \rightarrow C_B^A \tilde{Z}^B -\tilde{H}^A_B
\end{equation}

\begin{equation}\label{first generator}
\tilde{C}^{A}_B = \left( \begin{array}{cc}
\mu^{\alpha} \frac{\partial}{\partial \mu^{\beta}} - \frac{1}{4}\delta^{\alpha}_{\beta}(\langle\mu \frac{\partial}{\partial\mu}\rangle+\langle\lambda\frac{\partial}{\partial \lambda}\rangle)  & \mu^{\alpha} \frac{\partial}{\partial \lambda_{\beta}} \\
\lambda_{\alpha} \frac{\partial}{\partial \mu^{\beta}} & \lambda_{\alpha} \frac{\partial}{\partial \lambda_{\beta}}- \frac{1}{4}\delta_\alpha^\beta(\langle\mu \frac{\partial}{\partial\mu}\rangle+\langle\lambda\frac{\partial}{\partial \lambda}\rangle)
\end{array} \right).
\end{equation}
And in this case, we use the modified twistor coordinates $\tilde{Z}^{A} = \binom{\mu^{\alpha}}{\lambda_{\alpha}}, \quad 
\frac{\partial}{\partial \tilde{Z}^{B}} = \binom{\partial / \partial \mu^{\beta}}{\partial / \partial \lambda_{\beta}}$, $\tilde{\delta}^A_B =\left( \begin{array}{cc}
\delta^{\alpha}_{\beta}& 0 \\
0 & \delta_\alpha^\beta
\end{array} \right)$ and

$$\tilde{H}^A_B = \left( \begin{array}{cc}
\frac{1}{4}\delta^{\alpha}_{\beta}(\langle\mu \frac{\partial}{\partial\mu}\rangle+\langle\lambda\frac{\partial}{\partial \lambda}\rangle)  & 0 \\
0 & \frac{1}{4}\delta_\alpha^\beta(\langle\mu \frac{\partial}{\partial\mu}\rangle+\langle\lambda\frac{\partial}{\partial \lambda}\rangle)
\end{array} \right).$$
We will, of course, also have to change our definitions for generator matrices in equation \ref{Generator} to remove the dotted indices by contraction with the auxiliary vector $z_{\alpha\dot{\alpha}}$:

1. The translation matrix

\begin{equation}
P_{\alpha}^{\beta} = z_{\dot{\alpha}}^{\beta} P_{\alpha}^{\dot{\alpha}} = z_{\dot\alpha}^{\beta} \lambda_{\alpha} \frac{\partial}{\partial \mu_{\dot{\alpha}}} = \sqrt{2}\lambda_{\alpha} \frac{\partial}{\partial \mu_{\beta}}
\end{equation}

2. The (dotted) Lorentz transformation matrix

\begin{equation}
\begin{aligned}
\tilde{J}^{\alpha \beta} &= z_{\dot{\beta}}^{\beta} z_{\dot{\alpha}}^{\alpha} \widetilde{J}^{\dot{\alpha} \dot{\beta}} \\
&= z_{\dot{\beta}}^{\beta} z_{\dot{\alpha}}^{\alpha} \left( \mu^{\dot{\alpha}} \frac{\partial}{\partial \mu^{\dot{\beta}}} + \mu^{\dot{\beta}} \frac{\partial}{\partial \mu^{\dot{\alpha}}} \right) \\
&= \sqrt{2}\left(\mu^{\alpha} \frac{\partial}{\partial \mu^{\beta}} + \mu^{\beta} \frac{\partial}{\partial \mu^{\alpha}}\right)
\end{aligned}
\end{equation}

3. The special conformal transformation matrix

\begin{equation}
K^{\beta \alpha} = z_{\dot{\alpha}}^{\beta} K^{\alpha \dot{\alpha}} = z_{\dot{\alpha}}^{\beta} \mu^{\dot{\alpha}} \frac{\partial}{\partial \lambda_{\alpha}} = \mu^{\beta} \frac{\partial}{\partial \lambda_{\alpha}}
\end{equation}

4. The Dilatation

It is useful to recall some properties about the length of $z_{\alpha\dot{\alpha}}$ to show how the dilatation operator can be redefined. Since $\left(\sigma^{\mu}\right)^{\alpha \dot{\alpha}} \left(\sigma^{\nu}\right)_{\alpha \dot{\alpha}} = 2 \eta^{\mu \nu}$ and the unitary normalization $z^{a} z_{a} = \sqrt{2}$, the spinor has the norm $z^{\alpha \dot{\alpha}} z_{\alpha \dot{\alpha}} = \sqrt{2}$. Using these facts, we see that defining the modified dilatation by $z_{\beta \dot{\alpha}} D z^{\beta \dot{\alpha}} $ would give an extra $\sqrt{2}$ factor to the $\lambda_{\alpha} \frac{\partial}{\partial \lambda_{\alpha}}$ term in the dilatation. Hence, we redefine the operator by 

\begin{equation}
\begin{aligned}
\tilde{D} 
&= \frac{1}{2} z_{\beta \dot{\alpha}} \mu^{\dot{\alpha}}  \left( \lambda_{\alpha} \frac{\partial}{\partial \lambda_{\alpha}} - \frac{\partial}{\partial \mu^{\dot\alpha}} \right)z^{\beta \dot{\alpha}}  \\
&= \frac{\sqrt{2}}{2} \left(  \lambda_{\alpha} \frac{\partial}{\partial \lambda_{\alpha}} -  \mu_{\beta} \frac{\partial}{\partial \mu_{\beta}} \right)\\
\end{aligned}
\end{equation}

Using these operators, we are now ready to re-express the general conformal transformation in expression \ref{first generator}. In terms of the above modified conformal generators, we see immediately that we can write

\begin{equation}\label{raw generator}
\tilde{C}^{A}_B= \left( \begin{array}{cc}
 \frac{1}{2\sqrt{2}}\tilde{J}^{\alpha}_{\beta} +  \frac{1}{\sqrt{2}}\delta^\alpha_\beta\tilde{D} & K^{\alpha\beta }   \\
\frac{1}{\sqrt{2}}P_{\alpha\beta}  & \frac{1}{2}J_{\alpha}^{\beta} - \frac{1}{\sqrt{2}}\delta_\alpha^\beta\tilde{D}
\end{array} \right).
\end{equation}

We have used the fact that

\begin{equation}
\tilde{D} = -\frac{1}{\sqrt{2}}\left\langle \lambda \frac{\partial}{\partial \lambda} \right\rangle +  \frac{1}{\sqrt{2}}\left\langle \mu \frac{\partial}{\partial \mu} \right\rangle
\end{equation}

\begin{equation}
 2 \mu_{\alpha} \frac{\partial}{\partial \mu^{\beta}}=\frac{1}{\sqrt{2}} \tilde{J}_{\alpha \beta}+\epsilon_{\alpha \beta}\langle\mu \frac{\partial}{\partial\mu}\rangle
\end{equation}

\begin{equation}
2 \lambda_{\alpha} \frac{\partial}{\partial \mu^{\beta}}=J_{\alpha \beta}+\epsilon_{\alpha \beta}\langle\lambda \frac{\partial}{\partial \lambda}\rangle
\end{equation}
Hence, the expression \ref{raw generator} is the general form of a conformal generator in $AdS_4$. This form serves as a foundation for further analysis, including constructing solutions to field equations and exploring the representation theory of the conformal group in twistor space. Note that the dilatations $\tilde{D}$ and Lorentz transformations $\tilde{J}^{\alpha}_{\beta}$, $J_{\alpha}^{\beta}$ appear along the diagonal, but the translations $P_{\alpha\beta}$ and special conformal transformations $K^{\alpha\beta }$ give purely off-diagonal contributions. We will see that expression \ref{raw generator} helps facilitate some manipulations regarding the closed conformal killing vectors in the pages to come. To conclude, the final form of the conformal generator encapsulates the symmetries of the system in a concise manner.  

\section{Twistor CKV contractions}

To obtain the generators in Poincaré covariant notation, we could require a contraction with some twistorial quantity. Recall that the derived infinity twistor can be used to raise/lower twistor indices\cite{bala20253d}. Hence, we find that using the infinity twistor in \ref{Infinity twistor}, whose form we have already derived, is appropriate.

\begin{equation}
    I_{A B}=\frac{k^{\prime}}{2\sqrt{2}}\left(\begin{array}{cc}
0 & \delta_\alpha^\beta \\
-\delta_\beta^\alpha & 0
\end{array}\right)
\end{equation}

However, contracting tensors requires careful consideration of their index positions. Defining the raised index infinity twistor ensures consistency in the contraction process. Hence, we will define its raised index matrix to contract the infinity twistor with the conformal generator. A reasonable requirement in the process would involve certain renormalization conditions \cite{bittleston2024ads4}.

\begin{equation}\label{normalization of infinity twistor}
I^{A B} I_{A B}= 4
\end{equation}
Note that in four dimensions, we have
$\delta_{\beta}^{\alpha} \delta_{\alpha}^{\beta}=\operatorname{dim}=4$. Hence, a natural pick for the raised infinity twistor would be

\begin{equation}
I^{A B}=\frac{ \sqrt{2}}{k^{\prime}} \begin{pmatrix} 
0 & \delta^{\alpha}_{\beta} \\
-\delta^{\beta}_{\alpha} & 0 
\end{pmatrix}
\end{equation}
whose inner product with $I^{A B}$ yields the desired normalization in equation \ref{normalization of infinity twistor}. We can finally define a new entity $\tilde{c}_{AB}$, interpreted as the lowered index form of the conformal generator through the infinity twistor.
\begin{equation}
\tilde{c}_{AB} = I_{AC} \tilde{C}_B^{C}
\end{equation}

We are careful not to call it $\tilde{C}_{AB}$, as regular lowering is achieved through the four-dimensional Levi-Civita symbol in twister space. However, like the 4D Levi-Civita symbol, the infinity twistor ensures the lowering process adheres to anti-symmetricity in the twistor space. On multiplying the infinity twistor with the conformal generator, we see that $\tilde{c}_{AB}$ evaluates to

\begin{equation}\label{infinitesimal_generators}
\tilde{c}_{AB} = \frac{k'}{2\sqrt{2}} 
\begin{pmatrix}
\frac{1}{\sqrt{2}} P_{\alpha\beta} & 
\frac{1}{2}J_{\alpha}^{\beta} - \frac{1}{\sqrt{2}}\delta_\alpha^\beta\tilde{D}\\[6pt]
-  \frac{1}{2\sqrt{2}}\tilde{J}^{\alpha}_{\beta} - \frac{1}{\sqrt{2}}\delta^\alpha_\beta\tilde{D}    & 
-K^{\alpha\beta}
\end{pmatrix}. 
\end{equation}

Expanding the matrix reveals the individual components of the lowered index conformal generator. 

\begin{equation}
\tilde{c}_{AB} = \frac{k'}{2\sqrt{2}} \begin{pmatrix}
\lambda_{\alpha}\frac{\partial}{\partial\mu^\beta} &  \lambda_{\alpha} \frac{\partial}{\partial \lambda_{\beta}} \\
-\mu^\alpha\frac{\partial}{\partial \mu^\beta} & -\mu^{\alpha}\frac{\partial}{\partial \lambda_\beta}
\end{pmatrix} - \tilde{H}_{AB}
\end{equation}
We can write the matrix into its symmetrized and antisymmetrized parts $\tilde{c}_{A B} = \frac{1}{2} \left( \tilde{c}_{(AB)} + \tilde{c}_{[AB]}\right)$. The symmetrized part is


\begin{equation}
\tilde{c}_{(AB)} = \frac{k'}{2\sqrt{2}} 
\begin{pmatrix}
\lambda_{\alpha} \frac{\partial}{\partial \mu^\beta} + \lambda_{\beta} \frac{\partial}{\partial \mu^\alpha} 
& \lambda_{\alpha} \frac{\partial}{\partial \lambda_{\beta}} + \lambda^{\beta} \frac{\partial}{\partial \lambda^{\alpha}} \\
-\mu^\alpha \frac{\partial}{\partial \mu^\beta} - \mu_\beta \frac{\partial}{\partial \mu_\alpha}
& -\mu^{\alpha} \frac{\partial}{\partial \lambda_\beta} - \mu^{\beta} \frac{\partial}{\partial \lambda_\alpha} 
\end{pmatrix} -\tilde{H}_{(AB)}
\end{equation}
But, due to the antisymmetric nature of the inner product 

\begin{equation}
\left\langle \lambda \frac{\partial}{\partial \lambda} \right\rangle = \lambda^{\alpha} \frac{\partial}{\partial \lambda^{\alpha}} = -\lambda_{\alpha} \frac{\partial}{\partial \lambda_{\alpha}}
\end{equation}

one can see that $\tilde{c}_{(A B)}I^{AB}$ vanishes. Therefore, the only non-zero terms of the expression $\tilde{c}_{A B} I^{AB}$ must come from its antisymmetric part. That is to say $\tilde{c}_{A B} I^{AB} = \frac{1}{2}\tilde{c}_{[A B]} I^{AB}$. And we find that $\tilde{c}_{A B} I^{AB}$ does not vanish in general. 

\section{Closed CKV conditions}

The standard action of the group $SL(4,\mathbb{C})$ gives the variation of the infinity twistor due to conformal transformations by the relation $\delta I_{BC}=C^A_{[B}I_{C]A}$. So, if the conformal generator is symmetric in A and B, the infinity twistor will be preserved. Therefore, one can guess that the generators of isometries can be attributed to the symmetric part of \( \tilde{c}_{AB} \). The antisymmetric part of \( \tilde{c}_{AB} \)  has six independent components (in 4D spacetime), of which one of them is proportional to the infinity twistor itself(giving the homogeneity operator). Hence, we postulate that the closed conformal Killing vectors in \( A(dS_4) \) are associated with the antisymmetric part of \( \tilde{c}_{AB} \). 

One must be careful to realize that the twistor index antisymmetrization \( \tilde{c}_{[AB]} \) does not quite give the antisymmetric parts of the $4\times4$ matrix. It only antisymmetrizes the 2-D subspaces in A and B. Furthermore, instead of extracting the antisymmetric parts of \(\tilde{c}_{AB} \) individually, we can just contract them with antisymmetrizing matrices. This process simplifies the treatment of the antisymmetric part by utilizing the contraction on a specific matrix basis we shall provide below, providing a systematic method to handle the antisymmetrization. The basis required is, of course, that of 4 $\times$4 antisymmetric matrices. With all twistor indices raised, we define a real basis of antisymmetric \(4 \times 4\) matrices using twistor notation:

$$
A^{(i)}{}^{AB}
$$
where $\quad i = 1, \dots, 6.$. We also introduce the normalization factor:
\[
N = \left( \frac{k'}{2\sqrt{2}} \right)^{-1} = \frac{2\sqrt{2}}{k'}.
\]
which scales the basis matrices to ensure that contraction with $\tilde{c}_{A B}$ produces appropriate normalizations. The following matrices explicitly provide the inner spinor structure and normalization of the basis elements that can be used for twistor calculations:

\[
A^{(1)}{}^{AB} = \frac{2\sqrt{2}}{k'}
\begin{pmatrix}
\epsilon^{\alpha\beta} & 0 \\
0 & 0
\end{pmatrix}, \quad
A^{(2)}{}^{AB} = \frac{2\sqrt{2}}{k'}
\begin{pmatrix}
0 & 0 \\
0 & \epsilon_{\alpha\beta}
\end{pmatrix}
\]

\[
A^{(3)}{}^{AB} = \frac{2\sqrt{2}}{k'}
\begin{pmatrix}
0 & \delta^{\alpha}_{\beta} \\
-\delta_{\alpha}^{\beta} & 0
\end{pmatrix}, \quad
A^{(4)}{}^{AB} = \frac{2\sqrt{2}}{k'}
\begin{pmatrix}
0 & (\sigma_1)^{\alpha}_{\beta} \\
-(\sigma_1)^{\alpha\beta} & 0
\end{pmatrix}
\]

\[
A^{(5)}{}^{AB} = \frac{2\sqrt{2}}{k'} i
\begin{pmatrix}
0 &  (\sigma_2)^{\alpha}_{\beta}\\
-(\sigma_2)_{\alpha}^{\beta} & 0
\end{pmatrix}, \quad
A^{(6)}{}^{AB} = \frac{2\sqrt{2}}{k'}
\begin{pmatrix}
0 & (\sigma_3)^{\alpha}_{\beta} \\
-(\sigma_3)_{\alpha}^{\beta} & 0
\end{pmatrix}
\]
where we have used the Pauli matrices:

\[
\sigma_1 = 
\begin{pmatrix}
0 & 1 \\
1 & 0
\end{pmatrix}, \quad
\sigma_2 = 
\begin{pmatrix}
0 & -i \\
i & 0
\end{pmatrix}, \quad
\sigma_3 = 
\begin{pmatrix}
1 & 0 \\
0 & -1
\end{pmatrix}.
\]
Therefore, a general $4\times4$ antisymmetric matrix in the spinor notation can be expressed as a linear combination of these basis elements.

\begin{equation}
    A^{AB} = \sum_{i=1}^6 a^iA^{(i)}{}^{AB}
\end{equation}
To ensure consistency between the twistor-based formalism and the covariant one, verifying the description derived in this chapter reproduces the expressions of closed conformal killing vectors, such as the one used in Chapter 3, is useful. That is to say that the expression

$$
\tilde{c}_{AB}A^{}{}^{AB} 
$$
gives us the closed conformal killing vectors in $AdS_4$. In Chapter 3, we picked the translation killing vector $-\partial_z$ with a potential function $\frac{1}{z}$. To obtain $-\partial_z$ from the twistor formalism we just set up, one expects that $-\partial_z$ must correspond to the part of the conformal generator matrix $\tilde{c}_{AB}$ that purely accounts for translations in the expression in \ref{infinetessimal generators}. Such a matrix is evaluated below and is obtained by isolating the upper left block and setting other generators to 0.

\begin{equation}\label{infinetessimal generators}
\tilde{c}_{AB}(P) = \frac{k'}{2\sqrt{2}} \begin{pmatrix}
\frac{1}{\sqrt{2}}P_{\alpha\beta} & 0\\
0 & 0
\end{pmatrix}
\end{equation}

The only non-zero contraction of the above matrix with $A^{AB}$ is with its component along the antisymmetric basis element $A^{(1)}{}^{AB}$. The contraction of the generator $\tilde{c}_{AB}(P)$ with $A^{(1)}{}^{AB}$ gives $\frac{1}{\sqrt{2}}P_{\alpha}^{\alpha} = \lambda_{\alpha} \frac{\partial}{\partial \mu_{\alpha}}$. We see that this is equal to the translation killing vector in covariant notation:

\begin{equation}
\small
\partial_z = \frac{-1}{\sqrt{2}}z_{\alpha \dot{\alpha}} \frac{\partial}{\partial x_{\alpha \dot{\alpha}}} = \frac{-1}{\sqrt{2}}z_{\alpha \dot{\alpha}} \epsilon^{\alpha \beta} \epsilon^{\dot{\alpha} \dot{\beta}} \lambda_{\beta} \frac{\partial}{\partial \mu^{\dot{\beta}}} = \frac{-1}{\sqrt{2}}z^{\beta \dot{\beta}} \lambda_{\beta} \frac{\partial}{\partial \mu^{\dot{\beta}}} = -\lambda_{\beta} \frac{\partial}{\partial \mu_{\beta}}.
\end{equation}
Hence, $\tilde{c}_{AB}(P)A^{(1)}{}^{AB} = -\partial_z$ is the conformal killing vector for translations. This expression shows the compatibility of the twistor-based translation generator with the standard spacetime differential operator, thereby validating our formalism. So, we have provided a clear algebraic prescription for extracting closed twistor-space operators and translating them to their spacetime counterparts, allowing deeper insight into the symmetry structure of field equations. 

In conclusion, we are primed to summarize the main result of the computations in this chapter: the twistor quantity $\tilde{c}_{AB}A^{AB}$ gives us the conformal killing vectors expressed in the twistor language. From this, the mass ladder operators are re-expressed as 

\begin{equation}
    D_k \equiv \tilde{c}_{AB}A^{AB} - kQ
\end{equation}
where Q is the associated function of the conformal killing vector $\tilde{c}_{AB}A^{AB}$. The massless field equations are expressed compactly as 
\begin{equation}
    \phi(x)  =\int_X \left.\tau f(Z)\right|_X\quad.
\end{equation}
Putting the two together, we obtain massive solutions by the action of the operator on the massless solution to give us the massive spectra.

\begin{equation}
(\tilde{c}_{AB}A^{AB} - kQ) \int_X \left.\tau f(Z)\right|_X \quad.
\end{equation}
This relation encodes the mass-dependent constraints on fields in twistor space imposed by closed conformal symmetry generators.

\chapter{Conclusions and Discussions}


\section{Brief summary of novel results}

This dissertation provides a novel method to construct a mass spectrum of scalar fields in conformally flat spacetimes, explicitly demonstrated for $AdS_4$. We began with the solution for the conformally coupled wave equation for massless scalar fields\cite{adamo2013twistor} \cite{penrose1984spinors}

\begin{equation}
\begin{aligned}
    &(\square + R/6 )\phi = 0 ,\\
    & \phi(x)_{AdS_4} =\left. k^{\prime}z \int_{\tilde{X}}\langle\lambda d \lambda\rangle f(\tilde{Z})\right|_{\tilde{X}}.
\end{aligned}
\end{equation}
where we have used modified twistor coordinates $\tilde{Z}^A=\left(\mu^\alpha, \lambda_\alpha\right)$ using $\mu^\alpha = z_{\dot{\alpha}}^\alpha \mu^{\dot{\alpha}}$. By borrowing the definition of a contact form 
$\tau  = 2 I_{A B} \tilde{Z}^A d \tilde{Z}^B$ from \cite{bittleston2024ads4}, we found that the above integral takes on a more compact form in

\begin{equation}\label{recap phi}
    \phi(x)  =\int_{\tilde{X}} \left.\tau f(\tilde{Z})\right|_{\tilde{X}}
\end{equation}
where we have defined the infinity twistor for $AdS_4$ as

\begin{equation}
    I_{A B}=\frac{k^{\prime}}{2 \sqrt{2}}\left(\begin{array}{cc}0 & \delta_\alpha^\beta \\ -\delta_\beta^\alpha & 0\end{array}\right)
\end{equation} 
which agrees with the matrix suggested in \cite{bala20253d} up to normalization. From this, we showed that we can generate a spectrum of massive solutions with mass $M(n) =  n^2 \pm n\sqrt{17} +2
, \quad n \in \mathbb{Z}$ using the action of conformal generators in twistor space

\begin{equation}
\tilde{c}_{AB} = \frac{k'}{2\sqrt{2}} 
\begin{pmatrix}
\frac{1}{\sqrt{2}} P_{\alpha\beta} & 
\frac{1}{2}J_{\alpha}^{\beta} - \frac{1}{\sqrt{2}}\delta_\alpha^\beta\tilde{D}\\[6pt]
-  \frac{1}{2\sqrt{2}}\tilde{J}^{\alpha}_{\beta} - \frac{1}{\sqrt{2}}\delta^\alpha_\beta\tilde{D}    & 
-K^{\alpha\beta}
\end{pmatrix}
\end{equation}
by its contraction with $4\times4$ antisymmetric matrices $A^{AB}$ subtracted by the potential function Q times the conformal weight k $ = \frac{-3\pm\sqrt {17}}{2}$.

\begin{equation}\label{recap mass}
(\tilde{c}_{AB}A^{AB} - kQ) \int_{\tilde{X}} \left.\tau f(\tilde{Z})\right|_{\tilde{X}}
\end{equation}
The above gives us novel twistor integral formulae for massive scalar fields. In Chapter 3, we put the above equation to use by specifically utilizing a translation generator to obtain the nth massive solution at the boundary of $AdS_4$

\begin{equation} 
    \phi_{k+n}(x)=(-1)^n \left. \frac{k^{\prime}(k+1)}{z^{n-1}} \int_{\tilde{X}}\langle\lambda d \lambda\rangle f(Z)\right|_{\tilde{X}}.
\end{equation}
And in its bulk:

\begin{equation} 
    \phi_{k+n}(x)=(-1)^n k^{\prime} \left[\left(n k+\frac{n^2+ n}{2}\right) \partial_z^{n-1} I +z \partial_z^n I \right]
\end{equation}

\begin{equation}
\begin{aligned}
&= k^{\prime} \Bigg[ (-1) \left( n k +  \frac{n^2+ n}{2}\right) \left. \int_{\tilde{X}} \langle \lambda \, d\lambda \rangle \, \lambda^{\alpha_1} \lambda^{\alpha_2} \dots \lambda^{\alpha_{n-1}} \frac{\partial}{\partial \mu^{\alpha_{n-1}}} \dots \frac{\partial f}{\partial \mu^{\alpha_1}} \right|_{\tilde{X}}  \\
& \quad +  z\left. \int_{\tilde{X}} \langle \lambda \, d\lambda \rangle \, \lambda^{\alpha_1} \lambda^{\alpha_2} \dots \lambda^{\alpha_n} \frac{\partial}{\partial \mu^{\alpha_n}} \dots \frac{\partial f}{\partial \mu^{\alpha_1}} \right|_{\tilde{X}} \Bigg].
\end{aligned}
\end{equation}
Finally, our results for the massive solutions in Chapter 3 should directly link to the Bessel-function solutions of the wave equation in Poincaré coordinates by:

\begin{equation}
    \phi_{\frac{-3 \pm \sqrt{17}}{2}+n} = e^{i\vec{p}.\vec{x}} |\vec{p}z|^{3/2}\left[ c_1 I_{\Delta_n - \frac{3}{2}}(|\vec{p}z|) + c_2 K_{\Delta_n - \frac{3}{2}}(|\vec{p}z|) \right]
\end{equation}
providing a fascinating insight into the geometric properties of Bessel functions and elucidating how twistor theory proves itself to be a consistent avenue facilitating the emergence of underlying complex geometry in physical-theoretic frameworks.

\section{Future directions for research}

\subsection{Converting results for dS}

Although most of our explicit computations focus on $AdS_4$, the formalism developed is inherently conformal and applicable to any four-dimensional conformally flat curved spacetime. The key ingredients, namely the massless twistor integral using the contact form in equation \ref{recap phi} by adopting the associated infinity twistor, can be adapted to other backgrounds such as dS spaces through small sign changes in R. Hence, on the action of the conformal generators by equation \ref{recap mass}, we obtain corresponding massive solutions. 

So we notice that the main difference observed as we switch spacetimes is the change in the infinity twistor $I_{AB}$ and that the operator $  \hat{H}_k = \square+\chi k(k+n-1) $ is curvature-dependent. Therefore, our framework is quite flexible and raises interesting research tangents for the future. Since the de Sitter boundary also carries a conformal structure, our twistor integral formulas could yield boundary correlators for a dS/CFT correspondence, opening a new route to compute late-time wavefunction coefficients. 

\subsection{Cosmology}

This method may also have interesting applications in areas of cosmology. For example, because any Friedmann–Robertson–Walker metric is conformally flat, one can adopt our AdS/dS machinery to such systems—potentially yielding twistor representations for massive perturbations in inflationary models. Building on Penrose’s conformal cyclic cosmology, one may envisage matching twistor data in the late-time boundary of one aeon to the next Big Bang.
In summary, this unified twistor approach may help model conformally flat cosmologies, laying the groundwork for a fully geometric treatment of primordial perturbations and their observational signatures. 

\subsection{Correlation functions} 

One of the most natural and compelling directions to proceed in the future is to construct correlation functions. After obtaining momentum‐eigenstate representatives on twistor space, one expects the radial integrals in AdS to collapse onto modified Bessel functions as seen before. With the Bessel profiles in hand, the next task will be to devise a “massive Penrose transform,” generalizing the classic cohomology isomorphism for massless fields to a twistor description for massive particles. This will yield a direct contour‐integral formula mapping twistor cohomology classes to massive fields or wavefunctions. Finally, armed with momentum‐eigenstate transforms and their Bessel modes, one can try to insert these representatives into twistor‐space action functionals and compute two- and three-point correlators.

The link between boundary twistor functions and bulk scalar field modes could offer a route to computing two-point and higher-point functions via integral transforms. Extending these methods to graviton correlators would advance strides towards understanding the underlying complex structure of gravitation fields and phenomena. 

\subsubsection{Conclusion}

This dissertation has introduced a novel geometric framework rooted in twistor theory for constructing the mass spectrum of massive scalar fields in $AdS_4$. The twistor integral formulae we derived are computationally consistent, recasting mass spectral data in purely geometric terms. Furthermore, the method admits generalization to other conformally flat spacetimes, providing an interesting direction for twistor research ahead.

\appendix

\newpage
\printbibliography

\end{document}